\documentclass[aps,prd,10pt,twocolumn,superscriptaddress,showpacs,longbibliography,nofootinbib]{revtex4-2}

\usepackage{amsmath}
\usepackage{amssymb}
\usepackage{amsthm}
\usepackage{CJK}
\usepackage{url,bm}
\usepackage{array}
\usepackage[svgnames]{xcolor}
\usepackage{longtable}
\usepackage{threeparttable}
\usepackage{booktabs}
\usepackage{enumitem}
\usepackage{graphicx}
\usepackage[caption=false]{subfig}
\usepackage{aas_macros}
\usepackage{orcidlink}

\definecolor{romared}{RGB}{142,0,28}
\usepackage{hyperref}
\hypersetup{
    pdfnewwindow=true,      
    colorlinks=true,       
    linkcolor=romared,          
    citecolor=romared,        
    filecolor=romared,      
    urlcolor=romared        
}

\def\bi{\begin{itemize}[noitemsep,leftmargin=*]
\setlength\itemsep{1em}
        }
\def\ei{\end{itemize}}

\newcommand{\github}[1]{\href{https://github.com/#1}{\includegraphics[width=10pt]{github.pdf}}}

\makeatletter
\def\@bibstyle{apsrev4-2-etal10}
\makeatother

\date{\today}

\begin{document}

\begin{CJK*}{UTF8}{gbsn}


\title{Impacts of the Eddington Ratio Distribution on High-Energy Neutrino and Gamma-Ray Emission from Coronae of Active Galactic Nuclei}

\author{Yu-Jia Wei (魏煜佳)\,\orcidlink{0000-0002-9775-2692}}
\email{yjw5518@psu.edu}
\affiliation{Department of Astronomy and Astrophysics, The Pennsylvania State University, 525 Davey Laboratory, University Park, PA 16802, USA}
\affiliation{Institute for Gravitation and the Cosmos, The Pennsylvania State University, University Park, PA 16802, USA}

\author{Demma Al-Fadhel\,\orcidlink{0009-0000-5502-0699}}
\affiliation{Department of Physics, The Pennsylvania State University, University Park, Pennsylvania 16802, USA}

\author{Kohta Murase\,\orcidlink{0000-0002-5358-5642}}
\email{murase@psu.edu}
\affiliation{Department of Physics, The Pennsylvania State University, University Park, Pennsylvania 16802, USA}
\affiliation{Department of Astronomy and Astrophysics, The Pennsylvania State University, 525 Davey Laboratory, University Park, PA 16802, USA}
\affiliation{Institute for Gravitation and the Cosmos, The Pennsylvania State University, University Park, PA 16802, USA}
\affiliation{Department of Physics, The University of Tokyo, Bunkyo, Tokyo 133-0033, Japan}
\affiliation{Center for Gravitational Physics and Quantum Information, Yukawa Institute for Theoretical Physics, Kyoto, Kyoto, 606-8502, Japan}

\date{submitted 24 December 2023}

\begin{abstract}
The coronae of active galactic nuclei (AGNs), which dominate the cosmic X-ray background, have been considered as dominant sources of the all-sky astrophysical neutrino intensity in the 10-100 TeV range. The Eddington ratio is a key quantity characterizing black-hole accretion, and its distribution among AGNs contributes to systematic uncertainty in testing the AGN population as sources of high-energy neutrinos. In this work, we construct an observationally motivated Eddington-ratio distribution, accounting for its dependence on X-ray luminosity and redshift, and investigate its impact on high-energy emission within the magnetically powered corona framework.
Our representative models broadly reproduce the observed all-sky neutrino spectrum from tens of TeV to PeV energies, while accounting for the cosmic X-ray background and providing a substantial contribution to the MeV gamma-ray background. We find that the predicted all-sky neutrino intensity in the 10-100~TeV range is relatively robust against details of the Eddingto ratio distribution, whereas the intensity above $\sim100$ TeV is more sensitive to the population of low-Eddington-ratio AGNs. We also show that the diversity of Eddington ratios can introduce substantial scatter in the relation between neutrino and X-ray luminosities, depending on the model realization. Our results highlight the importance of measuring the Eddington ratios of individual AGNs and understanding the dependence of coronal properties on the Eddington ratio for more definitive multimessenger tests of the AGN-corona scenario.
\end{abstract}

\maketitle

\end{CJK*}

\section{Introduction}
\label{sec:intro}

Since IceCube first reported evidence for an all-sky astrophysical neutrino flux in 2013~\citep{IceCube_2013PhRvL.111b1103A,IceCube_2013Sci...342E...1I}, later confirmed at the $5.7\sigma$ level with three years of data~\citep{IceCube_2014PhRvL.113j1101A}, continued data accumulation and advances in analysis techniques have progressively refined measurements of its intensity and energy spectrum across the TeV-PeV energy range~\citep{IceCube_2020PhRvL.125l1104A,IceCube_2021PhRvD.104b2002A,IceCube_2022ApJ...928...50A,IceCube_2024PhRvD.110b2001A,IceCube_2026PhRvL.136l1002A,IceCube_2026PhRvD.113f2002A}.
High-energy neutrino production through hadronuclear ($pp$) or photohadronic ($p\gamma$) interactions is accompanied by gamma-ray emission, primarily through neutral-pion decay and subsequent electromagnetic cascades. However, if these gamma rays escape their sources without significant attenuation, their contribution to the extragalactic gamma-ray background (EGB) measured by \textit{Fermi}-LAT leads to strong tension with the nonblazar component of the EGB. 
Based on multimessenger analyses, \citet*{Murase_2016PhRvL.116g1101M} (see also Refs.~\cite{Capanema_2020PhRvD.101j3012C,Fang_2022ApJ...933..190F}) showed that a significant contribution should come from neutrino sources that are opaque to GeV-TeV gamma rays, commonly referred to as hidden neutrino sources, and suggested that the hearts of active galaxies are among the most promising sites for high-energy neutrino production (see Fig.~1 right of Ref.~\cite{Murase_2016PhRvL.116g1101M}). AGN coronae have been known to be dominant contributors to the cosmic X-ray background (CXB)~(e.g., Refs.~\cite{Gilli_2007A&A...463...79G,Ueda_2014ApJ...786..104U}).
Particle acceleration may occur in magnetically powered, collisionless coronae of AGNs, and hadronic interactions produce high-energy neutrinos, while accompanying gamma rays are attenuated and reprocessed through electromagnetic cascades. Such a gamma-ray-hidden neutrino source model~\citep{Murase_2020PhRvL.125a1101M} can explain the medium-energy neutrino data in the 10-100~TeV range without violating the \textit{Fermi}-LAT data, and predicted a spectral turnover in the 10~TeV range.

In 2022, the IceCube Collaboration reported evidence for $\sim1-10$~TeV neutrino emission from the nearby Seyfert galaxy NGC~1068~\citep{IceCube_2022Sci...378..538I} (see also Refs.~\cite{IceCube_2025ApJ...981..131A,IceCube_2025ApJ...995...11A,IceCube_2026ApJ..1000L..26A}), which had been identified as a promising neutrino source in the magnetically powered corona model~\citep{Murase_2020PhRvL.125a1101M} (see also Refs.~\cite{Kheirandish_2021ApJ...922...45K,Murase_2026arXiv260220145M}). Together with the \textit{Fermi}-LAT measurements~\citep{Ajello_2023ApJ...954L..49A} and MAGIC upper limits~\citep{Acciari_2019ApJ...883..135A}, this signal favors a compact emission region opaque to GeV-TeV gamma rays~\citep{Murase_2022ApJ...941L..17M,Das_2024ApJ...972...44D,Blanco_2025PhRvD.112l3016B,Das_2026ApJ..1009L..27D,Ma_2026PhRvD.114j3006M}, supporting this model.
Subsequent theoretical studies have investigated particle acceleration and transport in turbulent AGN coronae in the context of NGC~1068~\citep{Eichmann_2022ApJ...939...43E,Fiorillo_2024ApJ...974...75F,Lemoine_2025A&A...697A.124L,Wang_2026PhRvD.113f3002W,Murase_2026arXiv260220145M,Carpio_2026ApJ..1005...61C,Testagrossa_2026ApJ..1004....4T,LeBihan_2026A&A...712A.218L}.
Following earlier searches~\citep{IceCube_2025ApJ...981..131A,IceCube_2025ApJ...988..141A}, the IceCube Collaboration also reported evidence for collective neutrino emission from other X-ray-bright Seyfert galaxies~\citep{IceCube_2026ApJ..1000L..26A,IceCube_2026ApJ..1000L..37A}, several of which have been studied using various corona models~\citep{Murase_2024ApJ...961L..34M,Yang_2025ApJ...995..166Y,Murase_2026arXiv260220145M,Eichmann_2026A&A...713A.208E,Carpio_2026ApJ..1005...61C,Testagrossa_2026ApJ..1004....4T,Li_2026arXiv260727658L,Mukhopadhyay_2026arXiv261100198M}.
Importantly, IceCube recently found evidence for a spectral break or curvature near 30~TeV in the all-sky neutrino spectrum~\citep{IceCube_2026PhRvL.136l1002A,IceCube_2026PhRvD.113f2002A}. This feature is consistent with the theoretical predictions of \citet*{Murase_2020PhRvL.125a1101M}, providing further support for the magnetically powered corona model~\citep{Murase_2026arXiv260220145M}.

While the magnetically powered AGN corona model can account for the all-sky neutrino flux in the $10$-$100$~TeV range~\citep{Murase_2020PhRvL.125a1101M} (see also Refs.~\cite{Fiorillo_2025ApJ...989..215F,Carpio_2026ApJ..1005...61C,Murase_2026arXiv260220145M}), whether AGN coronae alone can account for the observed flux up to PeV energies remains an open question.
The all-sky neutrino spectrum has shown a possible dip around 300~TeV, and additional contributions may be required at higher energies~\cite{Murase_2016PhRvL.116g1101M}. For example, cosmic rays escaping from the jets of radio galaxies embedded in galaxy clusters and groups could produce PeV neutrinos through $pp$ interactions with the ambient gas~\citep{Fang_2018NatPh..14..396F,Murase_2020PhRvL.125a1101M}, and radiatively inefficient accretion flows (RIAFs) in low-luminosity AGNs could also supply the PeV component~\citep{Kimura_2015ApJ...806..159K,Kimura_2021NatCo..12.5615K,Murase_2026arXiv260220145M}. Other models invoke neutrino production in blazar jets~\citep{Murase_2014PhRvD..90b3007M,Padovani_2015MNRAS.452.1877P,Palladino_2019ApJ...871...41P}. Ref.~\cite{Winter_2026PhRvD.113l3043W} discussed whether a single source population could account for both the observed spectral break near 30~TeV and the extension of the diffuse neutrino spectrum to PeV energies. 
Within the AGN corona framework, variations in coronal properties across the AGN population may extend the diffuse neutrino spectrum to PeV energies~\citep{Yang_2026ApJ..1003..116Y,Carpio_2026ApJ..1005...61C,Testagrossa_2026ApJ..1004....4T}.

Because the Eddington ratio governs the accretion state and affects coronal properties, a natural question is how the distribution of Eddington ratios across the AGN population shapes the all-sky neutrino spectrum, particularly its extension to PeV energies.
In this work, we first construct an observationally motivated joint AGN population density $\tilde{\rho}_{\rm AGN} (\log_{10}L_x,\log_{10}\lambda_{\rm Edd}; z)$ in intrinsic 2-10~keV X-ray luminosity $L_X$, Eddington ratio $\lambda_{\rm Edd}$, and redshift $z$, informed by observational studies of AGN accretion and galaxy populations~\citep{Ueda_2014ApJ...786..104U,Wright_2018MNRAS.480.3491W,Zou_2024ApJ...964..183Z,Zou_2025ApJ...992..176Z}. Importantly, the construction of this population density is independent of the choice of corona emission model, making it applicable to a broader range of AGN population studies. 
We then combine this population density with the magnetically powered AGN corona model of Refs.~\cite{Murase_2020PhRvL.125a1101M,Murase_2026arXiv260220145M} to investigate the effects of the Eddington-ratio distribution on the CXB, EGB, and ENB.

This paper is organized as follows. 
In Section~\ref{sect:model}, we outline our theoretical framework. We first describe the construction and properties of the Eddington-ratio-dependent AGN population. We then introduce the magnetically powered AGN corona model and explain how we combine the two models to calculate the all-sky background intensities. In Section~\ref{sect:representative_results}, we present the all-sky astrophysical multimessenger backgrounds for our representative models and investigate the contributions from AGNs with different $L_X$, $\lambda_{\rm Edd}$, and $z$. In Section~\ref{sect:parameter_dependence}, we examine the sensitivity of the predicted all-sky neutrino intensity to the Eddington-ratio limits, coronal size and its scaling with $\lambda_{\rm Edd}$, and coronal magnetization and turbulence. We summarize our findings in Section~\ref{sect:sum}.
Throughout this work, we adopt the relation $E = \varepsilon/(1+z)$, where $E$ and $\varepsilon$ are the energies in the observer and source rest frames, respectively, and $z$ is the redshift. We consider a flat $\Lambda$CDM cosmology with $\Omega_{\rm m}=0.3$, $\Omega_\Lambda=0.7$, and $H_0=70\,\mathrm{km\,s^{-1}\,Mpc^{-1}}$.

\section{Framework}
\label{sect:model}

To investigate the contributions of magnetized AGN coronae to the CXB, EGB, and ENB, we combine an observationally motivated AGN population model that explicitly accounts for the Eddington-ratio distribution with the magnetically powered AGN corona framework of Refs.~\cite{Murase_2020PhRvL.125a1101M,Murase_2026arXiv260220145M}.

We consider both quasithermal and nonthermal electron (and positron) populations in the coronae. Quasithermal electrons (and positrons) upscatter optical/UV photons from the accretion disk, producing X-rays that contribute to the CXB. The resulting X-ray spectrum can be described by thermal and/or bulk Comptonization (e.g., Refs.~\cite{Haardt_1993ApJ...413..507H,Grovselj_2026ApJ..1001...64G}).Inverse Compton scattering by nonthermal electrons (and positrons) can generate an additional spectral component extending into the MeV band, which may contribute significantly to the cosmic MeV gamma-ray background~\citep{Inoue_2008ApJ...672L...5I}.
In addition, accelerated protons produce not only high-energy neutrinos but also gamma rays through $pp$ and $p\gamma$ interactions, and the Bethe-Heitler pair production. The accompanying GeV-TeV gamma rays are absorbed in the coronae, and the electromagnetic cascades reprocess their energy into the MeV band, which may also contribute to the MeV gamma-ray background \citep{Murase_2020PhRvL.125a1101M}.

The all-sky background intensities are obtained by integrating the emission from individual AGNs over a joint population density in $L_X$, $\lambda_{\rm Edd}$, and $z$. We first describe the construction of this population density (Section~\ref{sect:population}) and its properties (Section~\ref{sect:population_results}), which are independent of the corona model, and then the corona model (Section~\ref{sect:corona}) and the calculation of the all-sky intensities (Section~\ref{sect:diffuse}).

\subsection{AGN Population and Eddington-Ratio Distribution}
\label{sect:population}

We construct the joint AGN population density $\tilde{\rho}_{\rm AGN} (\log_{10}L_x,\log_{10}\lambda_{\rm Edd}; z)$ by combining the galaxy stellar-mass function (SMF) with an observationally motivated specific accretion-rate distribution. 
We then renormalize the resulting distribution to reproduce the observed AGN X-ray luminosity function (XLF), ensuring a consistent population normalization for the CXB calculation. 
The joint AGN population density, in units of $\mathrm{Mpc^{-3}\,dex^{-2}}$, is defined as
\begin{equation}
\tilde{\rho}_{\rm AGN} (\log_{10}L_x,\log_{10}\lambda_{\rm Edd}; z) \equiv \frac{d^2 \rho_{\rm AGN}}{d\log_{10}L_X\,d\log_{10}\lambda_{\rm Edd}} (z),
\end{equation}
where $\rho_{\rm AGN}$ is the comoving AGN number density, $L_X$ is the intrinsic 2-10 keV X-ray luminosity, $\lambda_{\rm Edd} = L_{\rm bol}/L_{\rm Edd}$ is the Eddington ratio, and $L_{\rm Edd} \simeq 1.26\times10^{38}(M_{\rm BH}/M_\odot)\,\mathrm{erg\,s^{-1}}$ is the Eddington luminosity. In the following, we describe in detail how we construct $\tilde{\rho}_{\rm AGN} (\log_{10}L_x,\log_{10}\lambda_{\rm Edd}; z)$.

The luminosity-dependent bolometric correction is defined as $k_X(L_{\rm bol})\equiv L_{\rm bol}/L_X$, where $L_{\rm bol}$ is the bolometric luminosity. For a given X-ray luminosity $L_X$, we obtain $L_{\rm bol}$ by solving this implicit relation. To better reproduce the observational data over a wide luminosity range, we adopt a piecewise prescription for $k_X(L_{\rm bol})$. For $L_X \leq 10^{45}~\rm erg\,s^{-1}$, we use the relation from Ref.~\cite{Duras_2020A&A...636A..73D},
\begin{equation}
    k_X(L_{\rm bol}) = 10.96 \left[1+\left(\frac{\log_{10}(L_{\rm bol}/L_\odot)}{11.93}\right)^{17.79}\right].
\label{eq:kX_Duras}
\end{equation}
For $L_X > 10^{45}~\rm erg\,s^{-1}$, we use the relation from Ref.~\cite{Hopkins_2007ApJ...654..731H},
\begin{equation}
    k_X(L_{\rm bol}) = 10.83 \left(\frac{L_{\rm bol}}{10^{10}L_\odot}\right)^{0.28} + 6.08 \left(\frac{L_{\rm bol}}{10^{10}L_\odot}\right)^{-0.02}.
\label{eq:kX_Hopkins}
\end{equation}
This hybrid prescription is motivated by the limitations of each relation. The relation of \citet{Duras_2020A&A...636A..73D} gives a slightly better fit to the $k_X$ distribution at $L_X \lesssim 10^{45}\,\mathrm{erg\,s^{-1}}$, but it rises steeply and exceeds the data at $L_X\gtrsim10^{45}\,\mathrm{erg\,s^{-1}}$, where it is extrapolated beyond the luminosity range of their sample.
On the other hand, we note that the choice of the $L_X$-$L_{\rm bol}$ relation affects the predicted all-sky neutrino intensities only by a factor of $\sim2$, within systematic uncertainties considered in previous work \citep{Murase_2026arXiv260220145M} (see Appendix~\ref{sect:lx_lbol_effect}).

Next, to relate the black hole mass $M_{\rm BH}$ to the host-galaxy stellar mass $M_\star$, we allow for a possible luminosity dependence of the intrinsic mass relation. This is motivated by differences in the empirical scaling relations inferred for AGN samples spanning different luminosity ranges \citep{Reines_2015ApJ...813...82R,Mountrichas_2023A&A...672A..98M}. We parameterize this relation as
\begin{equation}
    M_{\rm BH}(M_\star,L_X) = M_{\rm BH}^{\rm RV15}(M_\star) + \Delta M(L_X),
\label{eq:mass_relation}
\end{equation}
where $M_{\rm BH}^{\rm RV15}(M_\star)$ is given by the empirical relation of Ref.~\cite{Reines_2015ApJ...813...82R},
\begin{equation}
    M_{\rm BH}^{\rm RV15}(M_\star) = 10^{7.45}\,M_\odot \left(\frac{M_\star}{10^{11}\,M_\odot}\right)^{1.05}.
\label{eq:mass_relation_RV15}
\end{equation}
For simplicity, we adopt a power-law correction, $\Delta M(L_X)=A_M[L_X/(10^{44}\,\mathrm{erg\,s^{-1}})]^{\beta_M}$.
We constrain $A_M$ and $\beta_M$ using the Eddington-ratio distribution function (ERDF) derived from the BAT AGN Spectroscopic Survey (BASS) data release 2 \citep{Ananna_2022ApJS..261....9A}, together with the requirement that the inferred effective Eddington ratios satisfy $\lambda_{\rm Edd}^{\rm eff} \leq 30$. This yields $A_M=1.29\times10^7\,M_\odot$ and $\beta_M=0.83$, with details of the procedure given in Appendix~\ref{appendix:mass_relation}.

Following Refs.~\cite{Zou_2024ApJ...964..183Z,Zou_2025ApJ...992..176Z}, we define the specific X-ray accretion rate as $\lambda_X=L_X/M_\star$, expressed in $\mathrm{erg\,s^{-1}}\,M_\odot^{-1}$. 
We construct a hybrid conditional distribution, $p_{\rm hybrid}(\log_{10}\lambda_X\mid M_\star,z)$, which is defined as
\begin{equation}
p_{\rm hybrid}(\log_{10}\lambda_X\mid M_\star,z) 
\equiv 
\frac{d^2 \rho_{\rm AGN}/(d\log_{10}\lambda_X\,d\log_{10}M_\star)}{d\rho_{\rm gal}/d\log_{10}M_\star},
\label{eq:conditional_accretion_distribution}
\end{equation}
where $\rho_{\rm gal}$ is the comoving number density of galaxies. 
At $\log_{10}\lambda_X\geq31.5$, we adopt the broken power-law model of \citet{Zou_2024ApJ...964..183Z}. At lower accretion rates, we extend it with the Box-Cox form of \citet{Zou_2025ApJ...992..176Z}.
Because the low-accretion-rate distribution of \citet{Zou_2025ApJ...992..176Z} was derived from nearby galaxies within 50~Mpc, we adopt its functional form as a phenomenological extension to higher redshifts. Its amplitude and location parameter $\mu$ are adjusted at each $(M_\star,z)$ to ensure continuity and normalization,
\begin{equation}
\int_{27}^{\infty}p_{\rm hybrid}(\log_{10}\lambda_X\mid M_\star,z)\,d\log_{10}\lambda_X=1.
\label{eq:hybrid_normalization}
\end{equation}

Combining the galaxy SMF with the hybrid accretion-rate distribution, we obtain the joint AGN population density,
\begin{equation}
\begin{aligned}
    \tilde{\rho}_{{\rm AGN},i} (\log_{10}L_x,\log_{10}\lambda_{\rm Edd}; z) & = \mathcal{J} \, \frac{d\rho_{\rm gal}^{\rm W18}}{d\log_{10}M_\star} (z) \\
    & \times p_{\rm hybrid}(\log_{10}\lambda_X\mid M_\star,z),
\end{aligned}
\label{eq:raw_joint_population}
\end{equation}
where $d\rho_{\rm gal}^{\rm W18} / d\log_{10}M_\star$ is the redshift-dependent total galaxy SMF of \citet*{Wright_2018MNRAS.480.3491W}, expressed per decade in stellar mass. 
We adopt their two-component Schechter function with quadratic redshift-dependent parameter regressions given in their Table~A3, based on the combined GAMA, G10-COSMOS, and 3D-HST measurements. 
For a given $(L_X, \lambda_{\rm Edd})$, the corresponding $(M_\star, \lambda_X)$ is obtained from Eqs.~(\ref{eq:kX_Duras})-(\ref{eq:mass_relation_RV15}). The factor $\mathcal{J} \equiv \left|\partial(\log_{10}M_\star, \log_{10}\lambda_X)/\partial(\log_{10}L_X, \log_{10}\lambda_{\rm Edd})\right|$ is the absolute value of the Jacobian determinant of this transformation.
We evaluate the joint population over $0.05<z\leq4$ and $9.5\leq\log_{10}(M_\star/M_\odot)\leq12$, and extend it to $0<z\leq0.05$ by adopting the joint distribution at $z=0.05$.

We then renormalize the joint distribution to reproduce the intrinsic hard XLF at each $(L_X,z)$,
\begin{equation}
\begin{aligned}
\tilde{\rho}_{\rm AGN} (\log_{10}L_x,\log_{10}\lambda_{\rm Edd}; z) & = \frac{d\rho_{\rm AGN}^{\rm U14}}{d\log_{10}L_X} (z) \\
&\times \frac{\tilde{\rho}_{{\rm AGN},i}}{\int \tilde{\rho}_{{\rm AGN},i} \, d\log_{10}\lambda_{\rm Edd}'},
\end{aligned}
\label{eq:normalized_joint_population}
\end{equation}
where $d\rho_{\rm AGN}^{\rm U14} / d\log_{10}L_X$ is the intrinsic 2-10 keV AGN XLF of \citet{Ueda_2014ApJ...786..104U}, described by a luminosity-dependent density evolution (LDDE) model and expressed per decade in luminosity. 
We adopt the same lower luminosity limit of $L_X \geq 10^{41}\,\mathrm{erg\,s^{-1}}$ as in their hard X-ray sample. 

The conditional Eddington-ratio probability density function (CERPDF) at fixed $L_X$ and $z$, normalized by the XLF of \citet{Ueda_2014ApJ...786..104U}, is defined as
\begin{equation}
P_{\lambda_{\rm Edd}}(L_X;z) = \frac{\tilde{\rho}_{\rm AGN} (\log_{10}L_x,\log_{10}\lambda_{\rm Edd}; z)}{(\ln 10)\,\lambda_{\rm Edd}\,\dfrac{d\rho_{\rm AGN}^{\rm U14} (z)}{d\log_{10}L_X}},
\label{eq:conditional_eddington_probability}
\end{equation}
which satisfies $\int P_{\lambda_{\rm Edd}}(L_X;z)\,d\lambda_{\rm Edd}=1$.
We smooth $\ln[(\ln 10)\,\lambda_{\rm Edd}P_{\lambda_{\rm Edd}}]$ in sequence along $\log_{10}L_X$, $\log_{10}\lambda_{\rm Edd}$, and $\log_{10}(1+z)$. Each one-dimensional fit uses curvature-penalized cubic B-splines, with a target of eight effective degrees of freedom, and is limited to the region of positive density. After the three smoothing steps, we renormalize this distribution at each $(L_X,z)$ to a unit integral over $\log_{10}\lambda_{\rm Edd}$. We then multiply it by $d\rho_{\rm AGN}^{\rm U14} / d\log_{10}L_X$ to reconstruct $\tilde{\rho}_{\rm AGN} (\log_{10}L_x,\log_{10}\lambda_{\rm Edd}; z)$.

\subsection{Properties of the Constructed AGN Population}
\label{sect:population_results}

\begin{figure*}[!t]
\centering
\subfloat[]{\includegraphics[width=0.49\linewidth]{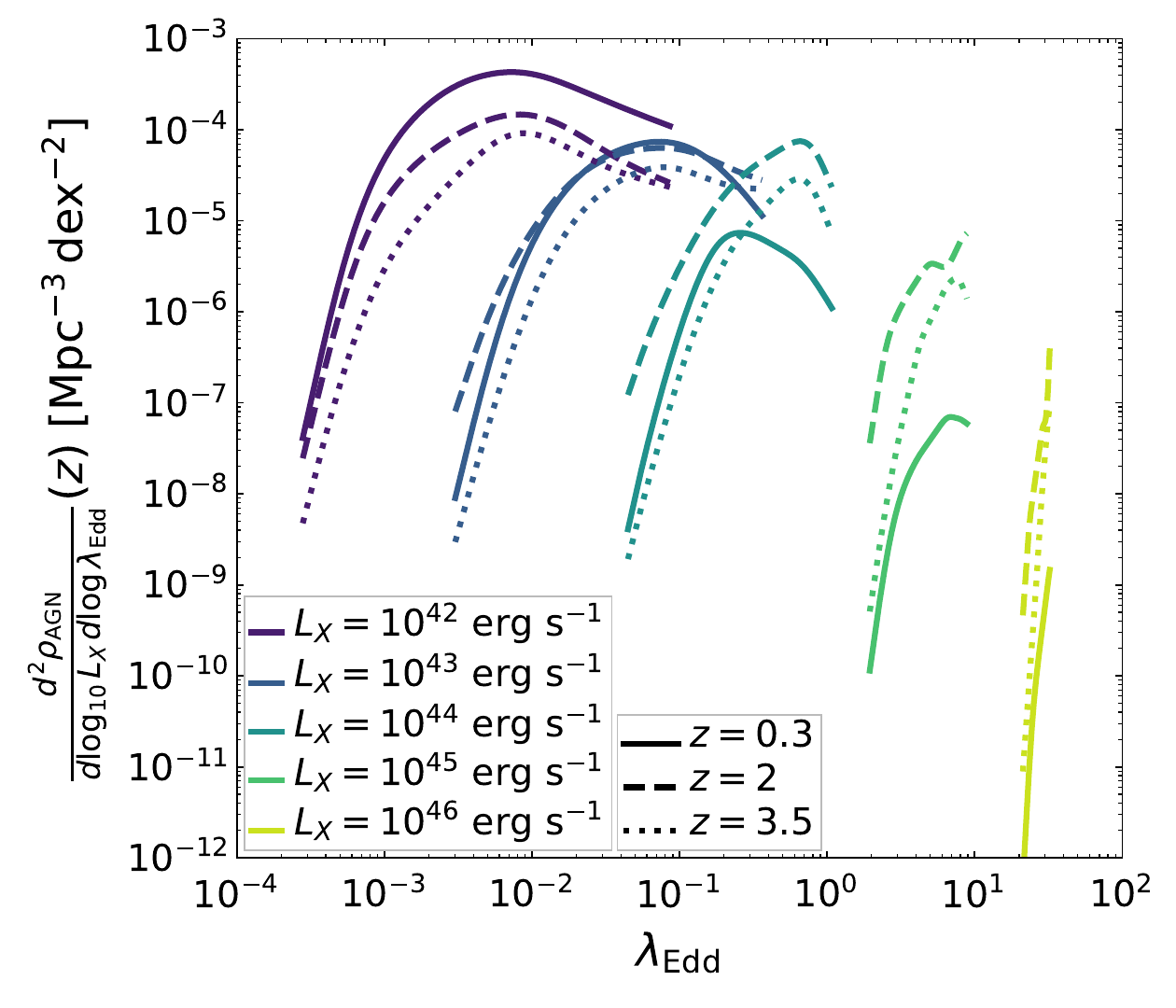}\label{fig:joint_population}}
\hfill
\subfloat[]{\includegraphics[width=0.49\linewidth]{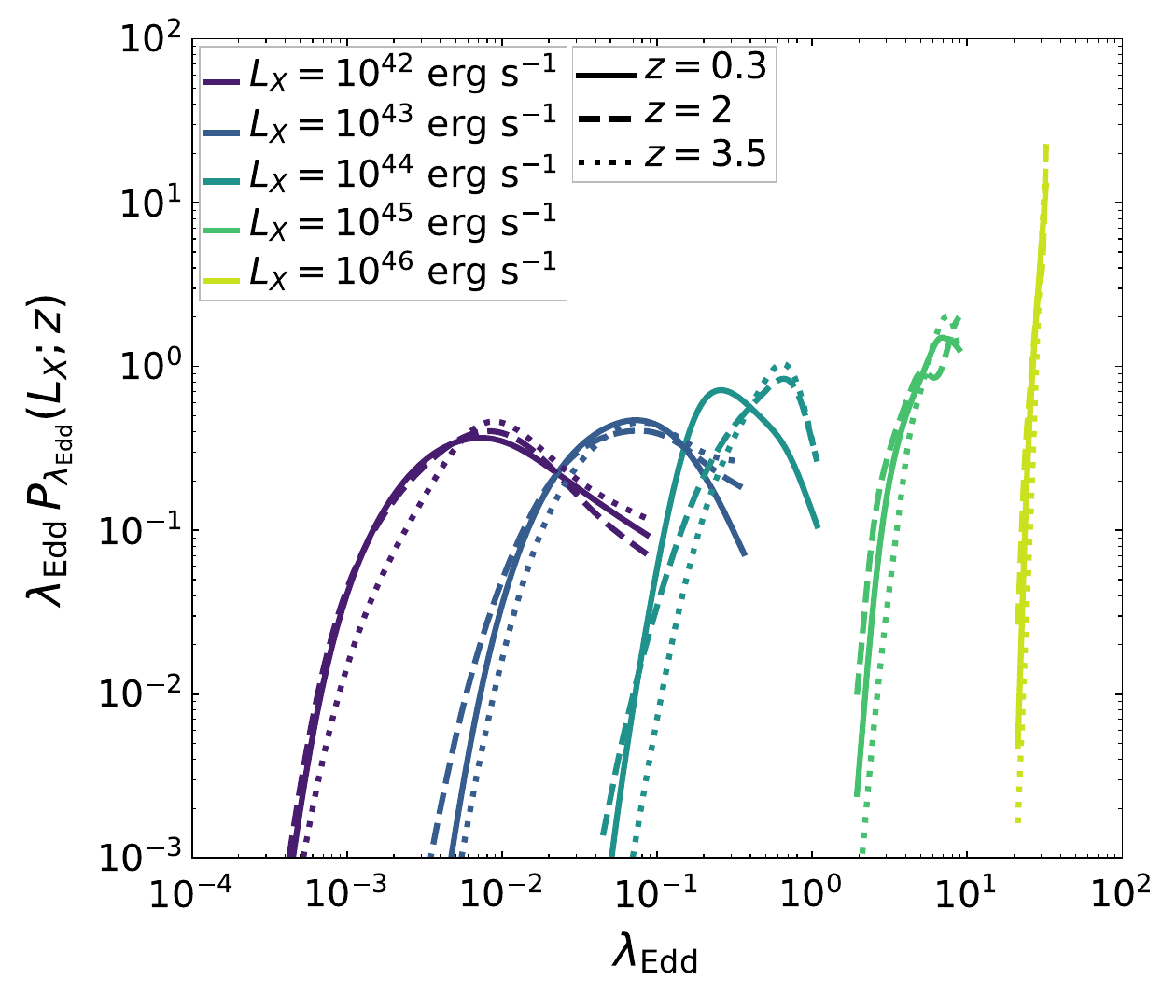}\label{fig:lambda_probability}}
\caption{(a) Joint AGN population density $\tilde{\rho}_{\rm AGN} (\log_{10}L_x,\log_{10}\lambda_{\rm Edd}; z)$ as a function of $\lambda_{\rm Edd}$. Colors indicate the intrinsic 2-10~keV luminosity $L_X$, and line styles indicate the redshift $z$, as labeled in the legend.
(b) CERPDF per unit $\ln\lambda_{\rm Edd}$, $\lambda_{\rm Edd}P_{\lambda_{\rm Edd}}(L_X;z)$. Colors and line styles are the same as in panel (a).}
\label{fig:population_distributions}
\end{figure*}

\begin{figure}[ht]
\centering
\includegraphics[width=\linewidth]{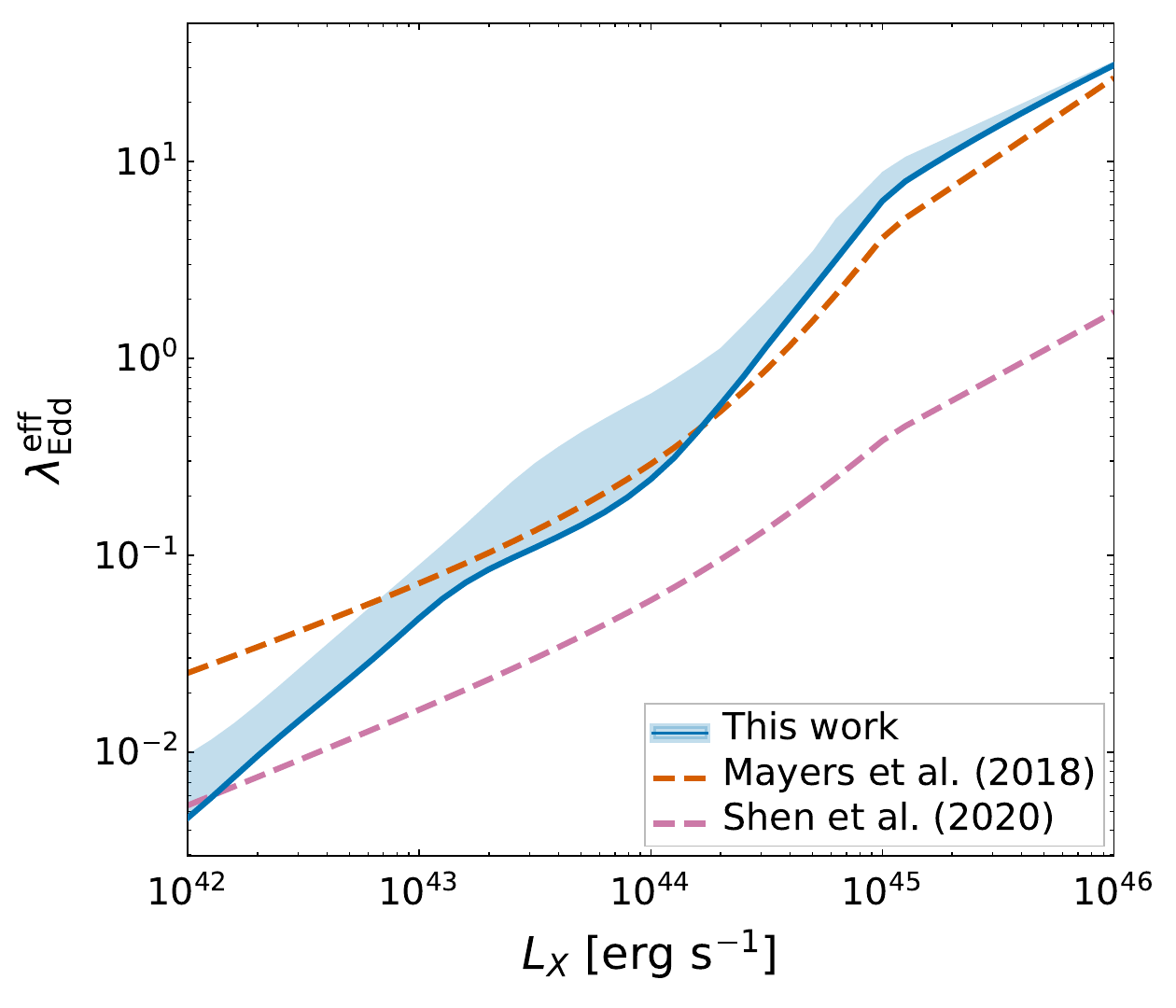}
\caption{Effective Eddington ratio $\lambda_{\rm Edd}^{\rm eff}(L_X,z)$ (Eq.~(\ref{eq:effective_eddington_ratio_z})) as a function of $L_X$. The solid blue curve shows the result at $z=0$, and the shaded band shows the range of $\lambda_{\rm Edd}^{\rm eff}$ over $0\le z\le4$. Orange and pink dashed curves show the relations of \citet{Mayers_2018arXiv180306891M} and \citet{Shen_2020MNRAS.495.3252S}, respectively.}
\label{fig:effective_lambda}
\end{figure}

\begin{figure*}[t]
\centering
\subfloat[]{\includegraphics[width=0.49\linewidth]{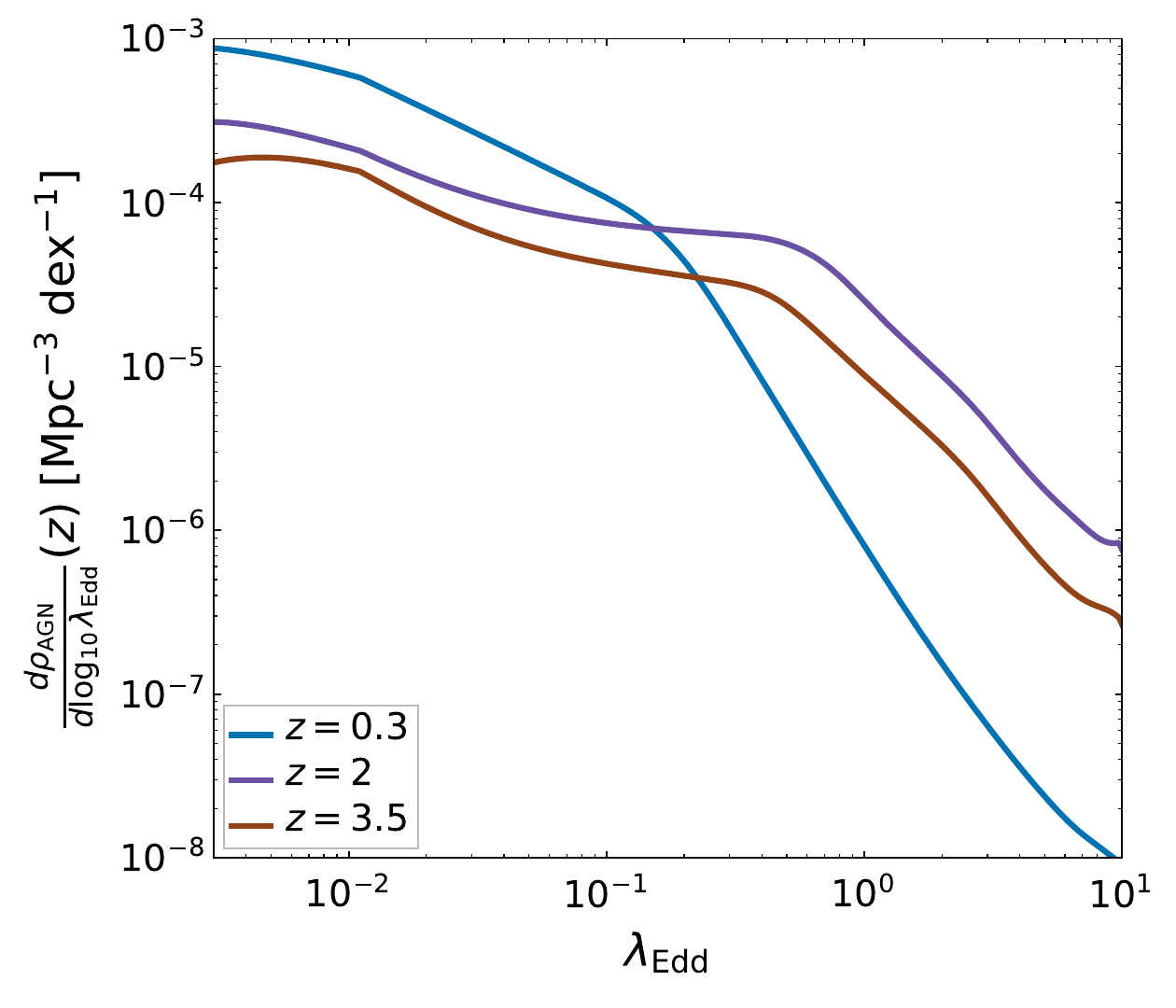}\label{fig:erdf}}
\hfill
\subfloat[]{\includegraphics[width=0.49\linewidth]{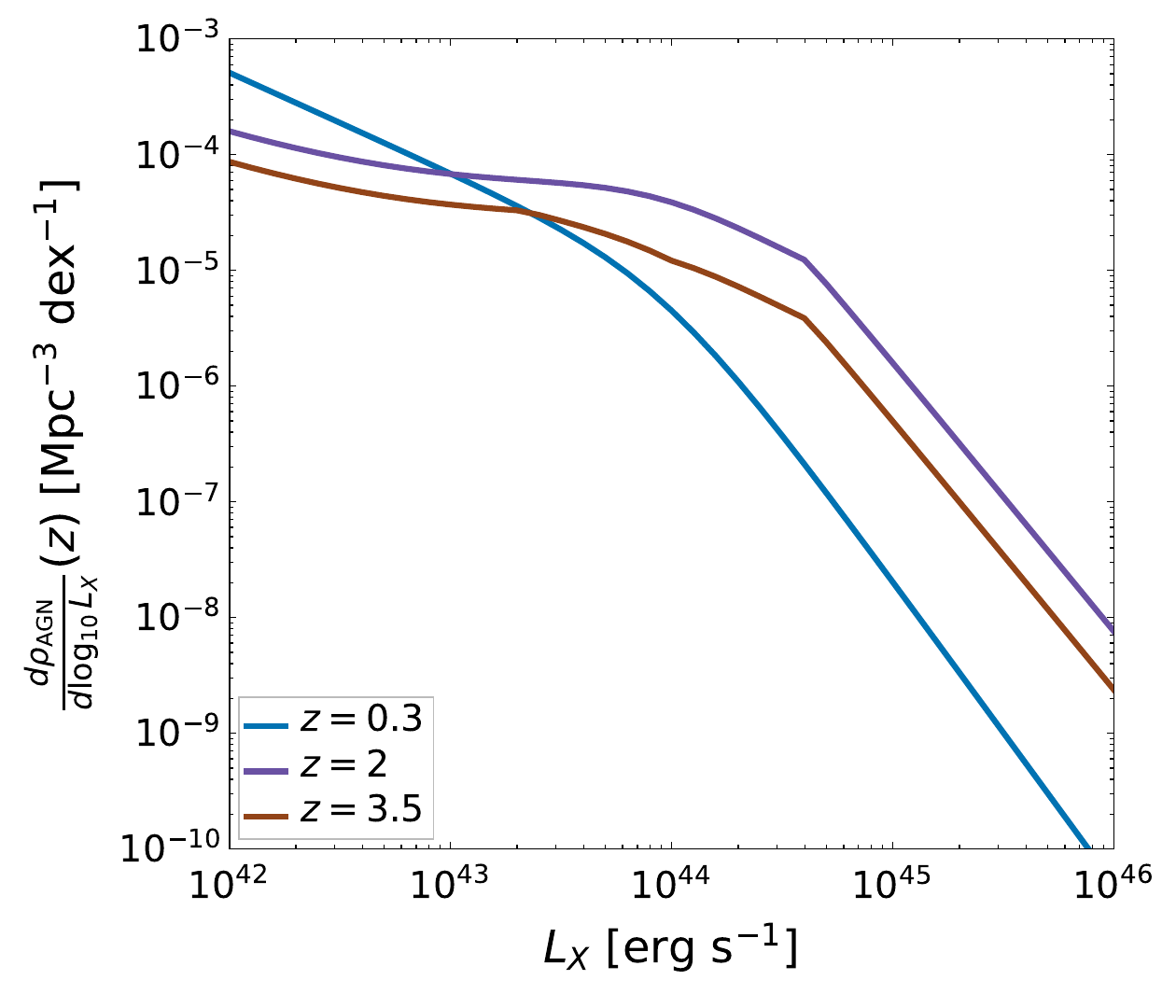}\label{fig:xlf}}
\caption{(a) the ERDF, $d\rho_{\rm AGN}/d\log_{10}\lambda_{\rm Edd}$, and (b) the XLF, $d\rho_{\rm AGN}/d\log_{10}L_X$, at $z=0.3$ (blue), 2 (purple), and 3.5 (red).}
\label{fig:erdf_xlf}
\end{figure*}

The joint AGN population density $\tilde{\rho}_{\rm AGN} (\log_{10}L_x,\log_{10}\lambda_{\rm Edd}; z))$, constructed in Section~\ref{sect:population}, is shown in Fig.~\ref{fig:joint_population}. 
We plot it as a function of $\lambda_{\rm Edd}$ for $\log_{10}[L_X/({\rm erg\,s^{-1}})]=42$, 43, 44, 45, and 46 (colors) and $z=0.3$, 2, and 3.5 (line styles). We impose no constraints on $\lambda_{\rm Edd}$ beyond those already built into the construction of $\tilde{\rho}_{\rm AGN} (\log_{10}L_x,\log_{10}\lambda_{\rm Edd}; z)$.
Similarly, Fig.~\ref{fig:lambda_probability} shows $\lambda_{\rm Edd} P_{\lambda_{\rm Edd}} (L_X;z)$, corresponding to the CERPDF per unit $\ln\lambda_{\rm Edd}$. The distributions illustrate how the relative abundance of AGNs at different $\lambda_{\rm Edd}$ depends on $L_X$ and $z$.

To describe the typical accretion state at a given $(L_X,z)$, we define the effective Eddington ratio, which is the peak of the population distribution per logarithmic Eddington-ratio interval:
\begin{equation}
\lambda_{\rm Edd}^{\rm eff}(L_X,z) = \operatorname*{arg\,max}_{\lambda_{\rm Edd}}\, \tilde{\rho}_{\rm AGN} (\log_{10}L_x,\log_{10}\lambda_{\rm Edd}; z).
\label{eq:effective_eddington_ratio_z}
\end{equation}
In Fig.~\ref{fig:effective_lambda}, the shaded blue area shows the range (minimum to maximum) of $\lambda_{\rm Edd}^{\rm eff}(L_X,z)$ over $0 \le z \le 4$, and the solid blue line shows the result at $z=0$. A least-squares fit of a broken power law in log space to the $z=0$ result gives
\begin{equation}
\lambda_{\rm Edd}^{\rm eff} \approx 0.11
\left[\frac{k_X(L_{\rm bol})}{20}\right]
\begin{cases}
(L_X/L_X^b)^{0.97}, & L_X \le L_X^b,\\[2pt]
(L_X/L_X^b)^{0.53}, & L_X > L_X^b,
\end{cases}
\label{eq:effective_eddington_fit}
\end{equation}
with $L_X^b = 1.4 \times 10^{43} \, {\rm erg\,s^{-1}}$ and a root-mean-square (RMS) residual of $0.06$~dex.

For comparison, we show two reference relations. The first is the $M_{\rm BH}$-$L_X$ scaling of \citet{Mayers_2018arXiv180306891M} (orange dashed line; Eq.~35 of \citealt{Murase_2026arXiv260220145M}), calibrated on reverberation-mapped AGNs at $z < 0.23$, which gives $\lambda_{\rm Edd}^{\rm eff} \propto k_X L_X^{0.42}$. 
The second is the relation adopted by \citet{Shen_2020MNRAS.495.3252S} (pink dashed line; Eq.~36 of \citealt{Murase_2026arXiv260220145M}), which is based on the X-ray-selected AGN sample at $z \sim 1.4$ from \citet{Nobuta_2012ApJ...761..143N}. 
For both relations, we convert between $L_{\rm bol}$ and $L_X$ with the hybrid luminosity-dependent bolometric correction (Eqs.~\ref{eq:kX_Duras}-\ref{eq:kX_Hopkins}).
At low luminosities ($L_X\sim10^{42}$-$10^{43}\,{\rm erg\,s^{-1}}$), our $\lambda_{\rm Edd}^{\rm eff}$ lies below the Mayers relations but above the Shen relation. Our method is independent of these earlier works, yet it gives broadly consistent Eddington ratios.
We note that $\lambda_{\rm Edd}^{\rm eff}$ is only a representative value, and it does not capture the full Eddington-ratio distribution. However, once we include the dispersion from this distribution, $\lambda_{\rm Edd}^{\rm eff}$ largely reproduces the all-sky neutrino emission from the full distribution.
The $\lambda_{\rm Edd}^{\rm eff}$-$L_X$ relation is therefore a useful indicator of the characteristic shape of the all-sky neutrino spectrum.

We also calculate the ERDF by integrating the joint population density over X-ray luminosity,
\begin{equation}
\dfrac{d\rho_{\rm AGN}}{d\log_{10}\lambda_{\rm Edd}} (z)
=\int \tilde{\rho}_{\rm AGN} (\log_{10}L_x,\log_{10}\lambda_{\rm Edd}; z) \,d\log_{10}L_X,
\label{eq:eddington_ratio_distribution_function}
\end{equation}
in units of $\mathrm{Mpc^{-3}\,dex^{-1}}$, where the integral covers the full luminosity range of the population.
Fig.~\ref{fig:erdf} shows the ERDF at different redshifts. 
\citet{Ananna_2022ApJS..261....9A} measured the intrinsic ERDF of local AGNs ($0.01\leq z\leq0.3$) from BASS. Because they adopt a different bolometric correction, their ERDF is not directly comparable with ours. However, when calibrating the intrinsic black-hole mass relation $M_{\rm BH}(M_\star,L_X)$ (Appendix~\ref{appendix:mass_relation}), we adopted the BASS bolometric correction and found that the resulting local ERDF is broadly consistent with theirs.

Finally, we obtain the XLF by marginalizing the joint AGN population density over the Eddington ratio,
\begin{equation}
\dfrac{d\rho_{\rm AGN}}{d\log_{10}L_X} (z) = \int \tilde{\rho}_{\rm AGN} (\log_{10}L_x,\log_{10}\lambda_{\rm Edd}; z) \, d\log_{10}\lambda_{\rm Edd}
\label{eq:xray_luminosity_function}
\end{equation}
Fig.~\ref{fig:xlf} shows the resulting XLF at different redshifts. By
construction, it reproduces the XLF of \citet{Ueda_2014ApJ...786..104U}.

\subsection{AGN Corona Model}
\label{sect:corona}
 
We exploit the publicly available numerical code~\citep{Murase_2020PhRvL.125a1101M,Murase_2026arXiv260220145M,Murase_AGNcorona_code} that has been used for AMES (Astrophysical Multimessenger Emission Simulator) (e.g., Refs.~\cite{Murase_2012ApJ...745L..16M,Murase_2015ApJ...805...82M,Murase_2018PhRvD..97h1301M,Murase_2022ApJ...941L..17M,Zhang_2023MNRAS.524...76Z,Murase_2024PhRvD.109j3020M,Wei_2026ApJ..1012...60W}). We also include a primary nonthermal electron (and positron) component, following the prescription presented in \citet*{Kheirandish_2021ApJ...922...45K}.
For each individual source characterized by $(L_X, \lambda_{\rm Edd})$, the model yields the spectral luminosities $L_\varepsilon(L_X, \lambda_{\rm Edd})$ of all-flavor neutrinos as well as escaping photons, including the Comptonized X-ray emission from nonthermal electrons and positrons, where $\varepsilon$ is the energy in the source rest frame.
We briefly summarize the model below and refer readers to these studies for details of the physical prescriptions and numerical calculations. 

The corona is characterized by a coronal compactness parameter $\mathcal{R}\equiv R_{\rm cor}/R_{\rm S}$, where $R_{\rm S}=2GM_{\rm BH}/c^2$ is the Schwarzschild radius, $M_{\rm BH}$ is the black hole mass, and a scale height $H=R_{\rm cor}/\sqrt{3}$. Ref.~\cite{Murase_2026arXiv260220145M} considered the possibility that $\mathcal{R}$ changes depending on $\lambda_{\rm Edd}$. Here, we consider this possibility more systematically.  
In particular, we adopt two prescriptions in which $\mathcal{R}$ depends on the Eddington ratio: a power-law scaling and a step function. In both cases, we impose $3\leq\mathcal{R}\leq30$. The lower bound corresponds to the innermost stable circular orbit of a non-spinning black hole, while the upper bound is a conservative choice motivated by X-ray observations indicating compact AGN coronae \citep{Wilkins_2012MNRAS.424.1284W,Fabian_2015MNRAS.451.4375F}.
\begin{itemize}
    \item \textbf{Power-law prescription.} We obtain the slope by fitting the hot-corona radii inferred from stacked optical-UV-X-ray spectra by Ref.~\cite{Chen_2025A&A...701A.144C}, which yields $\mathcal{R}\propto\lambda_{\rm Edd}^{-0.42}$. We set the normalization using NGC~1068. 
    We set the normalization using NGC~1068, for which we adopt a distance of 10~Mpc and an intrinsic 2-10~keV luminosity of $L_X=4\times10^{43}\,\mathrm{erg\,s^{-1}}$~\citep{Marinucci_2016MNRAS.456L..94M}. At this distance, black hole mass estimates based on water maser kinematics range from $\sim6\times10^6$ to $\sim1.2\times10^7\,M_\odot$, depending on the modeling of the maser disk~\citep{Lodato_2003A&A...398..517L,Gallimore_2023ApJ...951..109G,Gallimore_2024ApJ...975L...9G}. Given these systematic uncertainties, we assume a black hole mass of $M_{\rm BH}=10^7\,M_\odot$.
    For these values, our hybrid $L_X$-$L_{\rm bol}$ relation gives $L_{\rm bol}\simeq5.8\times10^{44}\,\mathrm{erg\,s^{-1}}$ and hence $\lambda_{{\rm Edd}}^{1068} \simeq 0.46$, whereas the \citet*{Hopkins_2007ApJ...654..731H} relation used in Ref.~\cite{Murase_2026arXiv260220145M} gives $\lambda_{{\rm Edd}}^{1068} \simeq 1.1$. Motivated by multimessenger constraints \citep{Das_2026ApJ..1009L..27D,Ma_2026PhRvD.114j3006M}, we adopt a compact coronal size of $\mathcal{R}=3$ for NGC~1068, which gives
    \begin{equation}
    \mathcal{R}(\lambda_{\rm Edd}) = 3\left(\frac{\lambda_{\rm Edd}}{0.46}\right)^{-0.42}.
    \label{eq:coronal_radius_eddington}
    \end{equation}
  \item \textbf{Step-function prescription.} As a simpler phenomenological alternative, we adopt
  \begin{equation}
  \mathcal{R}(\lambda_{\rm Edd})=
  \begin{cases}
  30, & \lambda_{\rm Edd}<0.4,\\
  3,  & \lambda_{\rm Edd}\geq0.4,
  \end{cases}
  \label{eq:coronal_radius_stepped}
  \end{equation}
  where the threshold $\lambda_{\rm Edd}=0.4$ corresponds to the break of the broken power-law fit to the ERDF predicted by our population model (Fig.~\ref{fig:erdf}). With this choice, NGC~1068 (for both $L_X$-$L_{\rm bol}$ relations) lies on the compact branch with $\mathcal{R}=3$, consistent with the power-law prescription.
\end{itemize}

Numerical simulations show that in accretion flows magnetic fields are generated through the magnetorotational instability~\citep{Balbus_1991ApJ...376..214B,Hawley_1991ApJ...376..223H,Hawley_1995ApJ...440..742H,Kawazura_2024arXiv240409252K}, and dissipation powers the corona~\citep{Jiang_2014ApJ...784..169J,Jiang_2019ApJ...885..144J}.
The magnetic energy is parametrized by 
$U_B = B^2 / 8\pi = P_{\rm th} / \beta$, where $B$ is the magnetic field strength, $P_{\rm th}$ is the proton thermal pressure in the limit of the virial temperature, and $\beta$ is the plasma beta. In the nonrelativistic limit,
the (turbulent) magnetic luminosity is $L_B \approx 8.5\times10^{43}\,{\rm erg\,s^{-1}} ~\tau_{{\rm T},-0.4} \, \zeta_e^{-1} \, \mathcal{R}_1^{-1/2} \, \beta^{-3/2} \, M_{{\rm BH},7.5}$, where $\zeta_e = 1$ is the pair-loading factor considering an electron-ion plasma, and $\tau_T$ is the coronal optical depth. The magnetically powered corona model requires $L_X<L_B$, which implies a low-$\beta$ plasma with $\beta \lesssim 1$-$10$. However, the magnetic energy in the corona should carry only a fraction of the accretion energy, so the entire corona cannot be too strongly magnetized, either~\citep{Murase_2026arXiv260220145M}.

The Comptonized coronal X-ray emission is modeled as a cutoff power-law spectrum normalized to the intrinsic 2-10 keV luminosity $L_X$. 
Following \citet*{Murase_2020PhRvL.125a1101M}, we adopt $\lambda_{\rm Edd}$-dependent relations for the photon index $\Gamma_X$ and cutoff energy $\varepsilon_{X,\rm cut}$. We then set $k_{\rm B}T_e=\varepsilon_{X,\rm cut}/2$ and infer the Thomson optical depth $\tau_{\rm T}$ from $\Gamma_X$ and $T_e$.
Besides, the disk emission is described using an optical/UV spectral template whose characteristic energy depends on the bolometric luminosity $L_{\rm bol}$ and black hole mass $M_{\rm BH}$.
The Comptonized X-ray photons, together with optical/UV photons from the accretion disk, provide the target radiation field for photomeson production, Bethe-Heitler pair production, and internal $\gamma\gamma$ attenuation. 

This work also includes a primary nonthermal electron (and positron) component motivated by particle acceleration through magnetic reconnection in turbulent AGN coronae \citep{Inoue_2008ApJ...672L...5I,Grovselj_2026ApJ..1001...64G,LeBihan_2026arXiv261009676L}. Assuming magnetic reconnections as a viable acceleration mechanism for electrons and positrons, we adopt a phenomenological power-law injection spectrum, $\dot{n}_{\varepsilon_e,\rm pri}^{\rm inj}\propto \varepsilon_e^{-s_e}$ for $\gamma_{e,\rm tr} \le \gamma_e \le \gamma_{e,\max}$, where $\varepsilon_e$ is the electron (and positron) energy in the source rest frame. 
The maximum Lorentz factor $\gamma_{e,\max}$ is poorly constrained, because radiative losses in AGN coronae do not strongly limit electron acceleration~\citep{Grovselj_2026ApJ..1001...64G}. For $s_e>2$, and with gamma rays above a few MeV absorbed in the corona, the escaping MeV emission is insensitive to its exact value. We adopt $\gamma_{e,\max}=10^4$.
For the transition Lorentz factor $\gamma_{e,\rm tr}$, we adopt the phenomenological scaling $\gamma_{e,\rm tr} = 1 + a_{e,\rm tr}\Theta_e$, where $\Theta_e = k_{\rm B}T_e/(m_e c^2)$, so that the nonthermal electrons start at a kinetic energy of $a_{e,\rm tr}k_{\rm B}T_e$. We take $a_{e,\rm tr}=6.79$, which gives $\gamma_{e,\rm tr}=4.4$ for $k_{\rm B}T_e=256$~keV as in Ref.~\cite{Inoue_2008ApJ...672L...5I}, comparable to the threshold of $\approx7$-$8\,k_{\rm B}T_e$ used to identify nonthermal electrons in Ref.~\cite{Grovselj_2026ApJ..1001...64G}.
The normalization of the primary electron (and positron) injection is parameterized by $\xi_{e,\rm nth}^L \equiv L_{e,\rm nth}^{\rm inj}/L_X$, where $L_{e,\rm nth}^{\rm inj}$ is the total injected nonthermal electron (and positron) power. Energetically, $L_{e,\rm nth}^{\rm inj}$ is bounded by the power dissipated into electrons (and positrons), which is promptly radiated owing to rapid radiative cooling~\citep{Grovselj_2026ApJ..1001...64G}, so that $L_{e,\rm nth}^{\rm inj}\lesssim L_{\rm bol}$. Because $L_{\rm bol}/L_X \sim 20$ \citep{Hopkins_2007ApJ...654..731H,Duras_2020A&A...636A..73D}, $\xi_{e,\rm nth}^L$ of order unity is energetically allowed.
These primary electrons (and positrons) are evolved together with the secondary electron-positron pairs produced by nonthermal protons, accounting for radiative cooling and electromagnetic cascades. 

In addition, we assume that nonthermal protons are stochastically accelerated in magnetized turbulent coronae. Their steady-state energy distribution is calculated by solving the Fokker-Planck equation, accounting for acceleration, energy losses, and particle escape. 
The energy diffusion coefficient scales as $D_{\varepsilon_p} \propto \eta_{\rm tur}^{-1} \varepsilon_p^q$, where $\varepsilon_p$ is the proton energy in the source rest frame.
Here $q$ is the effective energy diffusion index, which need not coincide with the spectral index of the turbulence power spectrum, and $\eta_{\rm tur}$ is a phenomenological parameter describing the acceleration efficiency~\citep{Murase_2020PhRvL.125a1101M,Murase_2026arXiv260220145M}. 
The proton injection is normalized by $f_{\rm inj}$. We fix the proton injection energy at $\varepsilon_{p,\rm inj}=1\,\mathrm{TeV}$ and adjust $f_{\rm inj}^{1\,\mathrm{TeV}}$ to set the normalization of the cosmic-ray component.
We adopt $q=5/3$, $1.9$ and $2.0$ in this work. 
Protons escape through spatial diffusion and radial infall. 
High-energy neutrinos are produced through $pp$ and $p\gamma$ interactions, while Bethe-Heitler pair production provides an important proton cooling channel. Secondary particles from these processes initiate electromagnetic cascades, with internal $\gamma\gamma$ absorption further producing electron-positron pairs and suppressing the escaping high-energy gamma-ray emission.

\subsection{All-Sky Background Intensity}
\label{sect:diffuse}

We calculate the all-sky high-energy neutrino and gamma-ray intensities by integrating the contributions from the AGN population over $L_X$, $\lambda_{\rm Edd}$, and $z$. The differential intensity of photons or neutrinos observed at energy $E$ is given by~\citep{Murase_2026arXiv260220145M}
\begin{equation}
\begin{aligned}
\Phi(E)=\frac{c}{4\pi H_0}\int_0^{z_{\max}}\frac{dz}{h(z)}\int d\log_{10}L_X\int d\log_{10}\lambda_{\rm Edd}\\
\times \tilde{\rho}_{\rm AGN} (\log_{10}L_x,\log_{10}\lambda_{\rm Edd}; z) \frac{L_{\varepsilon}(L_X,\lambda_{\rm Edd})}{\varepsilon},
\end{aligned}
\label{eq:diffuse_intensity}
\end{equation}
with $h(z)=[\Omega_{\rm m}(1+z)^3+\Omega_\Lambda]^{1/2}$,
where $\varepsilon = (1+z) E$ is the photon or neutrino energy in the source rest frame, $L_{\varepsilon}$ is the spectral luminosity per unit emitted energy of an individual source.
We adopt $z_{\max}=4$, consistent with the redshift range of our constructed AGN population. 
To account for AGNs potentially missed in X-ray surveys owing to Compton-thick obscuration, we include an additional correction factor $f_{\rm CT} \lesssim 2$ in the definition of $\tilde{\rho}_{\rm AGN}$~\citep{Ueda_2014ApJ...786..104U,Zou_2024ApJ...976....6Z}.
The population normalization and integration limits in $L_X$ and $\lambda_{\rm Edd}$ for the different emission components are specified in Section~\ref{sect:representative_results}.

\section{Results}
\label{sect:representative_results}

Within the magnetically powered corona model~\cite{Murase_2020PhRvL.125a1101M}, we define a model realization as a set of physical parameters for the corona and its nonthermal particles, including proton acceleration, coronal plasma properties, and a prescription for the Eddington-ratio dependence of the coronal size.
In this work, we consider three representative model realizations, labeled Models~A$^\prime$, C$^\prime$, and D$^\prime$. Model~A$^\prime$ (Model~C$^\prime$) adopts $q=5/3$ ($q=2$), analogous to Models~A and C of Ref.~\cite{Murase_2026arXiv260220145M}, while Model~D$^\prime$ adopts $q=1.9$.
We adopt the power-law prescription (Eq.~\ref{eq:coronal_radius_eddington}) as the representative choice for Model~A$^\prime$, and the step-function prescription (Eq.~\ref{eq:coronal_radius_stepped}) for Models~C$^\prime$ and D$^\prime$ throughout this work.
The remaining parameters are listed in Table~\ref{tab:diffuse_model_parameters}.

\begin{table}[t]
\centering
\caption{Parameters of the representative model realizations used to calculate the all-sky astrophysical multimessenger backgrounds. rotons are injected at $\varepsilon_{p,\rm inj}=1$~TeV in all models.}
\label{tab:diffuse_model_parameters}
\renewcommand{\arraystretch}{1.2}
\begin{tabular}{|c||c|c|c||c|c||c|c|c|}
\hline
Model & $q$ & $\eta_{\rm tur}$ & $f_{\rm inj}^{1\,\mathrm{TeV}}$ & $\alpha$ & $\beta$ & $\xi_{e,\rm nth}^{L}$ & $s_e$ & $\gamma_{e,\max}$ \\
\hline
Model A$^\prime$ & $5/3$ & $18$ & $4.0\times10^{-5}$ & $0.1$ & $1.0$ & $1.5$ & $2.1$ & $10^4$ \\
\hline
Model C$^\prime$ & $2.0$ & $2.0$  & $6.5\times10^{-5}$ & $0.1$ & $0.3$ & $3$ & $2.1$ & $10^4$ \\
\hline
Model D$^\prime$ & $1.9$ & $3.6$  & $3.3\times10^{-5}$ & $0.1$ & $0.5$ & $2$ & $2.1$ & $10^4$ \\
\hline
\end{tabular}
\end{table}

\subsection{Impacts on Properties of Individual AGNs}
\label{sect:single_source_properties}

\begin{figure*}[t]
\centering
\subfloat[]{\includegraphics[width=\textwidth]{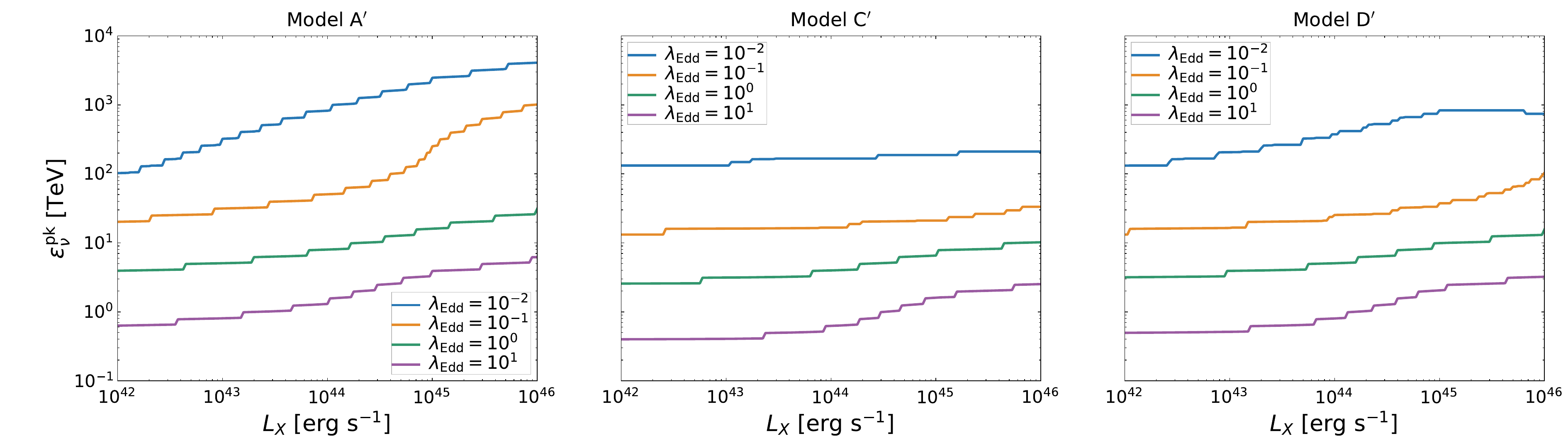}\label{fig:neutrino_peak_lx}}\\
\subfloat[]{\includegraphics[width=\textwidth]{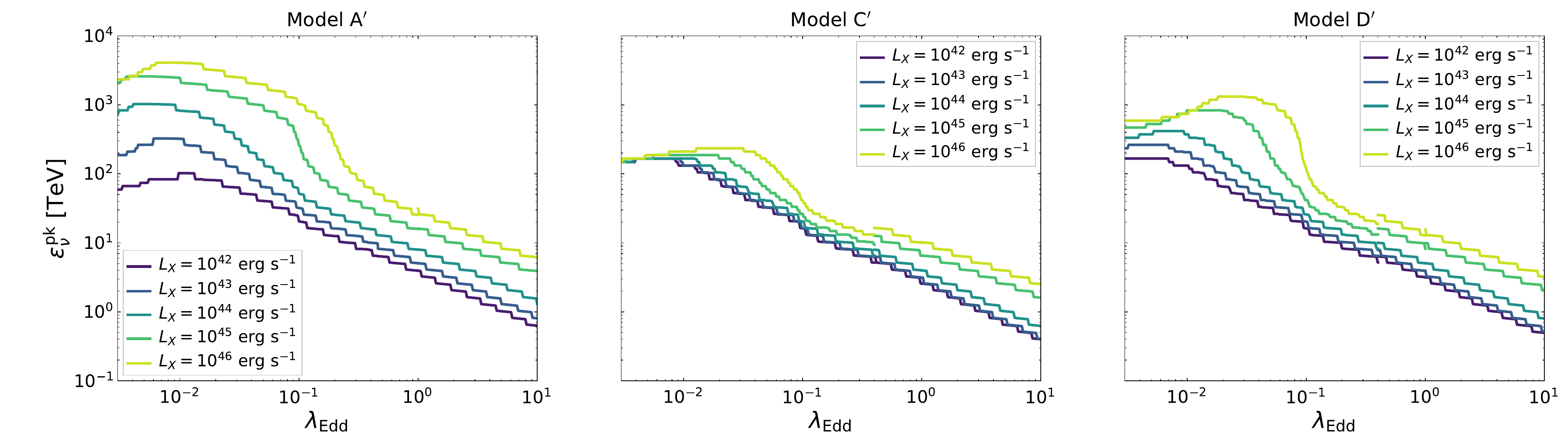}\label{fig:neutrino_peak_lambda}}
\caption{Source-frame neutrino peak energy, $\varepsilon_{\nu}^{\rm pk}$, for Models~A$^\prime$ (left), C$^\prime$ (middle), and D$^\prime$ (right).
(a) $\varepsilon_{\nu}^{\rm pk}$ as a function of $L_X$, for fixed Eddington ratios of $\lambda_{\rm Edd}=10^{-2}$, $10^{-1}$, $1$, and $10$.
(b) $\varepsilon_{\nu}^{\rm pk}$ as a function of $\lambda_{\rm Edd}$, for fixed $L_X=10^{42}$, $10^{43}$, $10^{44}$, $10^{45}$, and $10^{46}\,\mathrm{erg\,s^{-1}}$.
Colors are indicated in the legends.}
\label{fig:neutrino_peak}
\end{figure*}

\begin{figure*}[t]
\centering
\includegraphics[width=\textwidth]{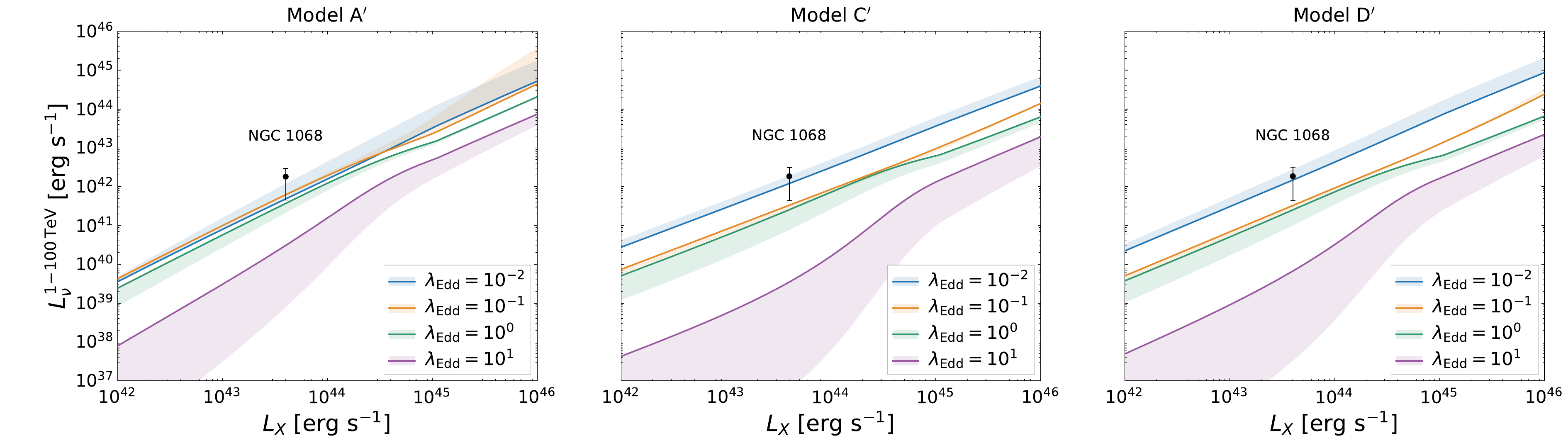}
\caption{Similar to Fig.~\ref{fig:neutrino_peak_lx}, but for the all-flavor neutrino luminosity integrated over 1-100~TeV, $L_\nu^{1-100\,\rm TeV}$. Solid curves show the results at $z = 0$, and shaded bands show the range over $0 \leq z \leq 4$. The black point and error bar in each panel show the best-fit neutrino luminosity of NGC~1068 inferred from IceCube data with the corresponding model realization and its $2\sigma$ range.}
\label{fig:neutrino_xray_luminosity}
\end{figure*}

\begin{figure*}[t]
\centering
\includegraphics[width=\textwidth]{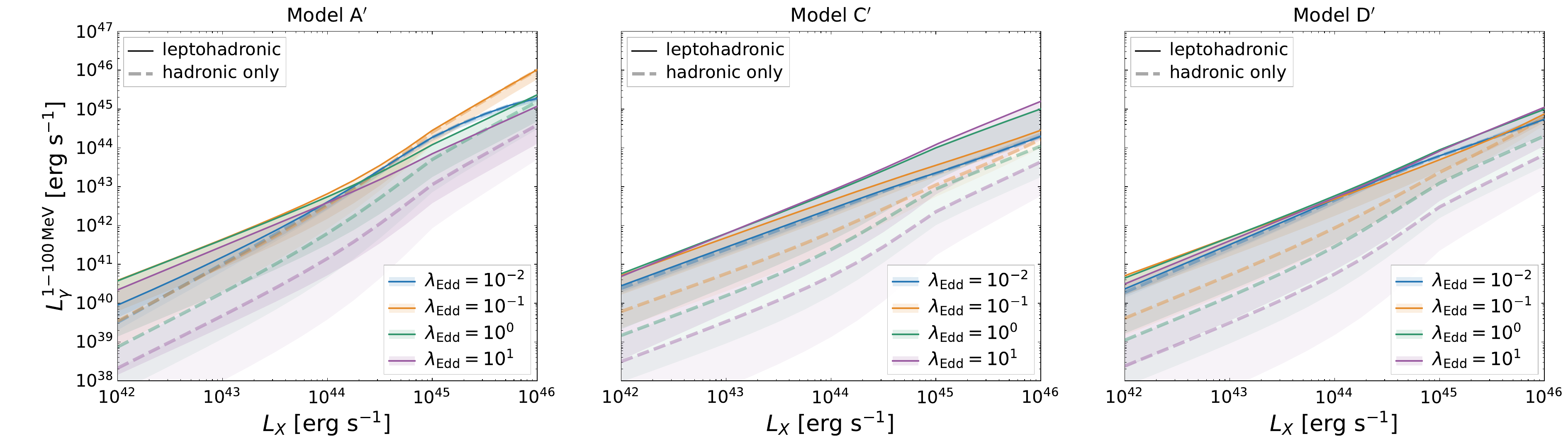}
\caption{Similar to Fig.~\ref{fig:neutrino_xray_luminosity}, but for the escaping gamma-ray luminosity integrated over $1-100$~MeV, $L_\gamma^{1-100\,\rm MeV}$. Solid curves show the total leptohadronic emission, including the contribution from primary nonthermal electrons (and positrons), and dashed curves show the hadronic contribution alone (i.e., $\xi_{e,\rm nth}^{L}=0$).
}
\label{fig:gamma_xray_luminosity}
\end{figure*}

Here, we investigate how the properties of individual neutrino-active galaxies are affected by the distribution of Eddington ratios. We examine the characteristic neutrino peak energy $\varepsilon_{\nu}^{\rm pk}$ as a function of $\lambda_{\rm Edd}$ and of $L_X$, as well as the all-flavor neutrino luminosity $L_\nu^{1-100\,\rm TeV}$ and the gamma-ray luminosity $L_\gamma^{1-100\,\rm MeV}$ as functions of $L_X$, as shown in Figs.~\ref{fig:neutrino_peak}-\ref{fig:gamma_xray_luminosity}.

For each source, as in Ref.~\cite{Murase_2026arXiv260220145M}, we define the source-frame neutrino peak energy as
\begin{equation}
\varepsilon_{\nu}^{\rm pk}(L_X,\lambda_{\rm Edd}) = \operatorname*{arg\,max}_{\varepsilon_\nu}\left[\varepsilon_\nu L_{\varepsilon_\nu}(\varepsilon_\nu,L_X,\lambda_{\rm Edd})\right],
\label{eq:source_neutrino_peak_energy}
\end{equation}
and the all-flavor neutrino and escaping gamma-ray luminosities as
\begin{align}
L_\nu^{1-100\,\rm TeV}(L_X,\lambda_{\rm Edd}) &= \int_{1\,\rm TeV}^{100\,\rm TeV} dE_\nu\, L_{E_\nu}(E_\nu,L_X,\lambda_{\rm Edd}),
\label{eq:integrated_neutrino_luminosity}\\
L_\gamma^{1-100\,\rm MeV}(L_X,\lambda_{\rm Edd}) &= \int_{1\,\rm MeV}^{100\,\rm MeV} dE_\gamma\, L_{E_\gamma}(E_\gamma,L_X,\lambda_{\rm Edd}).
\label{eq:integrated_gamma_luminosity}
\end{align}
In Figs.~\ref{fig:neutrino_xray_luminosity}-\ref{fig:gamma_xray_luminosity}, the solid curves show the results at $z=0$, and the shaded bands show the variation over $0 \le z \le 4$.

Fig.~\ref{fig:neutrino_peak} shows the source-frame neutrino peak energy $\varepsilon_{\nu}^{\rm pk}$ as a function of $L_X$ (panel a) and $\lambda_{\rm Edd}$ (panel b). In all models, $\varepsilon_{\nu}^{\rm pk}$ enerally increases with increasing $L_X$ at fixed $\lambda_{\rm Edd}$, and decreases with increasing $\lambda_{\rm Edd}$ at fixed $L_X$. Because $\varepsilon_{\nu}^{\rm pk}$ depends on $\lambda_{\rm Edd}$ at fixed $L_X$, the broad Eddington-ratio distribution considered in this work leads to a spread of peak energies among sources with the same $L_X$, which cannot be captured by a single effective Eddington ratio. 
In Model~A$^\prime$, the curves for different $L_X$ are widely separated at a given $\lambda_{\rm Edd}$, whereas in Models~C$^\prime$ and D$^\prime$ they lie much closer together. Because all the models use the same underlying AGN population, this difference reflects their distinct sensitivities to Eddington-ratio-dependent emission.

Fig.~\ref{fig:neutrino_xray_luminosity} shows the all-flavor neutrino luminosity integrated over 1-100~TeV, $L_\nu^{1-100\,\rm TeV}$, as a function of $L_X$ for fixed Eddington ratios of $\lambda_{\rm Edd}=10^{-2}$, $10^{-1}$, $1$, and $10$. 
We find that the Eddington-ratio distribution causes scattering in the $L_\nu^{1-100\,\rm TeV}-L_X$ relation.
For comparison, we show the all-flavor neutrino luminosity of NGC~1068 inferred from the IceCube data with each model realization, adopting $L_X=4\times10^{43}\,\mathrm{erg\,s^{-1}}$, $M_{\rm BH} = 10^7 M_\odot$, and $D_L=10$~Mpc. Our hybrid bolometric correction gives $\lambda_{\rm Edd}\simeq0.46$, at which both the power-law and step-function prescriptions give $\mathcal{R}\simeq3$. 
As a consistency check, we compare the all-flavor neutrino luminosity of NGC~1068 predicted by our representative models with that inferred from the IceCube data. For each model, we perform the inference using \texttt{NuSrcAgent}~\citep{Zhou_2026arXiv261133324Z} and determine the best-fit luminosity subject to the pressure constraint $P_{\rm CR}/P_{\rm th}\leq0.5$. We obtain the error bars by imposing the same constraint on the joint $2\sigma$ region, defined by $\Delta\mathrm{TS}\leq6.18$ relative to the unconstrained maximum, and projecting the resulting region onto the neutrino luminosity axis. For all three models, the inferred best-fit all-flavor neutrino luminosity is $\simeq1.8\times10^{42}\,\mathrm{erg\,s^{-1}}$, with a projected $2\sigma$ range of $\simeq(0.4$--$3)\times10^{42}\,\mathrm{erg\,s^{-1}}$. With the same parameters adopted for the diffuse emission, our three representative models predict $L_\nu^{1-100\,\rm TeV}\simeq(0.4$--$0.5)\times10^{42}\,\mathrm{erg\,s^{-1}}$, within the inferred $2\sigma$ range.

Fig.~\ref{fig:gamma_xray_luminosity} shows the escaping gamma-ray luminosity integrated over 1-100~MeV, $L_\gamma^{1-100\,\rm MeV}$, as a function of $L_X$ for fixed $\lambda_{\rm Edd}$. The dashed curves show the hadronic component alone, i.e., the emission from secondary particles produced by nonthermal protons and their electromagnetic cascades. This component is typically smaller than the total leptohadronic emission.
The dependence on $\lambda_{\rm Edd}$ at fixed $L_X$ is much weaker for $L_\gamma^{1-100\,\rm MeV}$ than for $L_\nu^{1-100\,\rm TeV}$ (Fig.~\ref{fig:neutrino_xray_luminosity}).
Combining the leptohadronic $L_\gamma^{1-100\,\rm MeV}$ predicted by our models with the point-source sensitivities of AMEGO-X, $\sim 1.5 \times 10^{-11}\,\mathrm{erg\,cm^{-2}\,s^{-1}}$ over 1-100~MeV in 3 years~\citep{Caputo_2022JATIS...8d4003C}, and COSI, $\sim1\times10^{-10}\,\mathrm{erg\,cm^{-2}\,s^{-1}}$ over 1-5~MeV in 2 years~\citep{Tomsick_2024icrc.confE.745T}, we roughly estimate the detection horizons of individual sources. For $L_X=10^{43}\,\mathrm{erg\,s^{-1}}$ ($10^{44}\,\mathrm{erg\,s^{-1}}$) with $0.1\leq\lambda_{\rm Edd}\leq1$, the horizon is $\sim15$~Mpc ($\sim50$~Mpc) for AMEGO-X and $\sim5$~Mpc ($\sim15$~Mpc) for COSI.

\subsection{All-sky Astrophysical Multimessenger Backgrounds}
\label{sect:diffuse_spectra}

\begin{figure*}[t]
\centering
\includegraphics[width=0.99\textwidth]{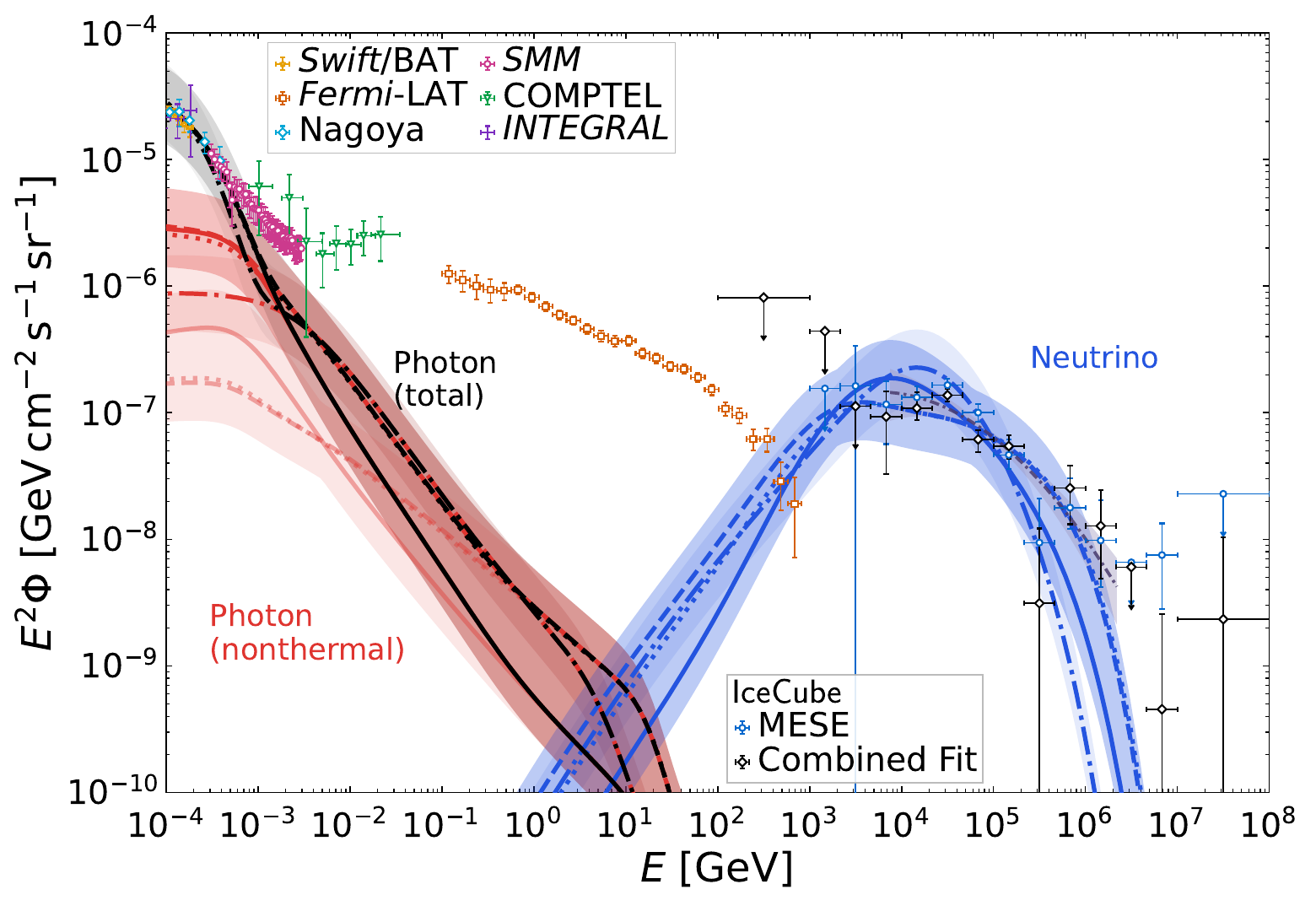}
\caption{All-sky astrophysical multimessenger intensities for the representative parameter sets listed in Table~\ref{tab:diffuse_model_parameters}. 
Solid, dashed, and dotted curves correspond to Models~A$^\prime$, C$^\prime$, and D$^\prime$, respectively, and dash-dotted curves to the MKM20PRL of Ref.~\cite{Murase_2026arXiv260220145M}.
Shaded bands indicate a factor-of-2 uncertainty, reflecting the systematic uncertainties of the AGN population model.
Colors denote nonthermal photons (red; faint red without primary nonthermal electron (and positron) injection, $\xi_{e,\rm nth}^{L}=0$), total photons (black), and all-flavor neutrinos (blue).
Data points show the X-ray and MeV backgrounds from Swift/BAT~\citep{Ajello_2008ApJ...689..666A}, INTEGRAL~\citep{Churazov_2007AandA...467..529C}, Nagoya~\citep{Fukada_1975ApandSS..32L...1F}, SMM~\citep{Watanabe_1997AIPC..410.1223W}, and COMPTEL~\citep{Weidenspointner_2000AIPC..510..467W}; the Fermi-LAT total extragalactic gamma-ray background for Galactic foreground model~A~\citep{Ackermann_2015ApJ...799...86A}; and the IceCube Combined Fit and MESE all-flavor segmented spectrum~\citep{DVN/ZBO52I_2026}.
The purple dash-dotted curve shows the IceCube log-parabola best fit~\citep{IceCube_2026PhRvL.136l1002A,IceCube_2026PhRvD.113f2002A}, with a shaded envelope constructed from the reported $1\sigma$ parameter uncertainties, neglecting parameter correlations.
}
\label{fig:diffuse_representative_power_law}
\end{figure*}

\begin{figure*}[t]
\centering
\includegraphics[width=\textwidth]{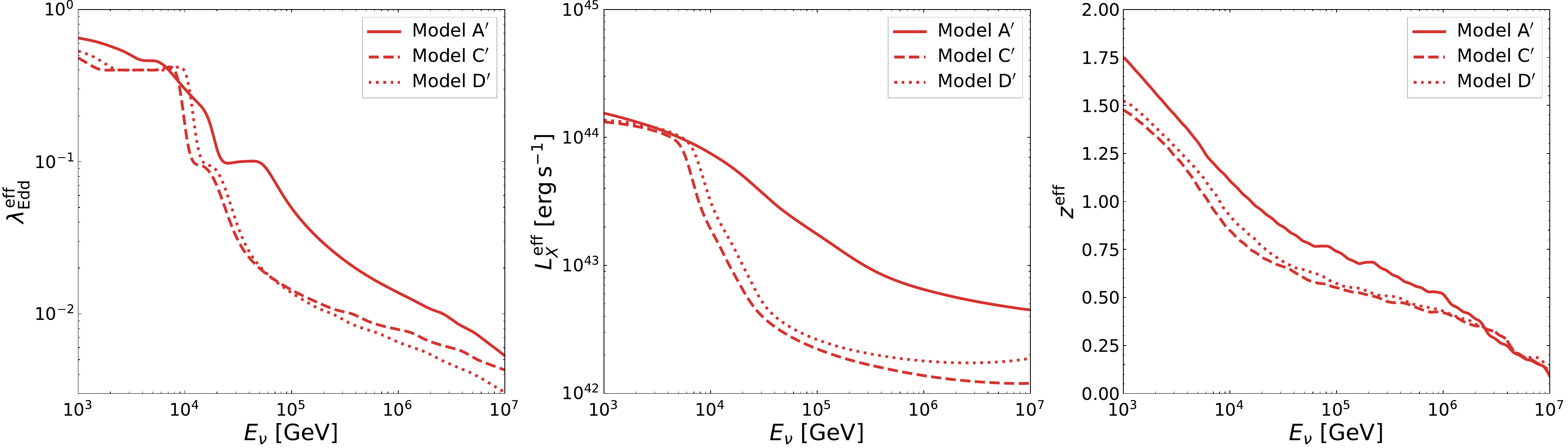}
\caption{Energy-dependent effective properties of the AGNs contributing to the all-sky all-flavor neutrino intensity: Eddington ratio (left), intrinsic $2-10$~keV luminosity (middle), and redshift (right). Solid, dashed, and dotted curves correspond to Models~A$^\prime$, C$^\prime$, and D$^\prime$, respectively. The curves are smoothed for display.
}
\label{fig:energy_dependent_population_contributions}
\end{figure*}

We calculate the all-sky high-energy neutrino and gamma-ray intensities using the framework described in Section~\ref{sect:model}. Throughout this work, we adopt $f_{\rm CT}=1.5$, for which our model reproduces the observed CXB. For the CXB calculation, we integrate over the full Eddington-ratio distribution of the AGN population constructed in Section~\ref{sect:population}, without imposing additional limits on $\lambda_{\rm Edd}$. For the EGB and ENB calculations, we restrict the integration to $3\times10^{-3}\leq\lambda_{\rm Edd}\leq10$. The lower limit corresponds to the critical Eddington ratio, $\lambda_{\rm Edd}^{\rm crit}\approx3\times10^{-3}$ for $\alpha=0.1$, below which the standard thin disk is expected to transition to a radiatively inefficient accretion flow~\citep{Mahadevan_1997ApJ...477..585M}. 
The upper limit of $\lambda_{\rm Edd}=10$ is a fiducial choice, as the collisionless conditions required for efficient stochastic proton acceleration are not guaranteed in super-Eddington flows but can still be met at moderately super-Eddington accretion rates~\citep{Kawanaka_2026arXiv260802269K}.
In Section~\ref{sect:eddington_limits}, we examine the sensitivity of our results to both integration limits and show that our main conclusions remain unchanged.
For all the all-sky fluxes, the population integration covers $10^{42}\leq L_X/(\mathrm{erg\,s^{-1}})\leq10^{46}$.

We present the predicted all-sky neutrino and photon backgrounds for the three representative model realizations described above, with the adopted parameters summarized in Table~\ref{tab:diffuse_model_parameters}.
For comparison, we also show the original results for Model~A (labeled as MKM20PRL) of Ref.~\cite{Murase_2026arXiv260220145M}. In Appendix~\ref{sect:lx_lbol_effect}, we discuss how the choice of bolometric correction affects the predicted neutrino intensity and show that MKM20PRL can still account for the IceCube data with our hybrid $L_X$-$L_{\rm bol}$ relation.

For the primary nonthermal electron (and positron) component, we adopt nonthermal electron (and positron) injection luminosities $L_e=\xi_{e,\rm nth}^{L}L_X$, with $\xi_{e,\rm nth}^{L}=1.5$, $3$, and $2$ for Models~A$^\prime$, C$^\prime$, and D$^\prime$, respectively, chosen to improve agreement with the observed MeV background.
For comparison with previous studies, we define the nonthermal electron (and positron) kinetic-energy-density fraction as $\xi_{e,\rm nth}^{U}\equiv U_{e,\rm nth}/(U_{e,\rm nth}+U_{e,\rm th})$, where $U_{e,\rm nth}$ and $U_{e,\rm th}$ are the kinetic energy densities of primary nonthermal and quasithermal electrons (and positrons), respectively. To order of magnitude, we have $U_{e,\rm nth} \sim \xi_{\rm nth}^{L}L_Xt_{\rm cool}/V_{\rm cor}$ and $U_{e,\rm th}\sim n_e k_{\rm B}T_e$, where $t_{\rm cool}$ is the characteristic electron (and positron) cooling timescale, $V_{\rm cor}=2\pi R_{\rm cor}^2H$ is the coronal volume, and $n_e$ is the quasithermal electron (and positron) number density. 
Consequently, even for a fixed $\xi_{\rm nth}^{L}$, the steady-state energy fraction $\xi_{e,\rm nth}^{U}$ varies with $L_X$ and $\lambda_{\rm Edd}$. 
At an observed energy of $1$~MeV, the all-sky photon emission is dominated by sources with characteristic properties of  $L_X \sim 10^{44}\,\mathrm{erg\,s^{-1}}$ and $\lambda_{\rm Edd} \sim 1$ across the three models. For these parameters, a steady-state calculation gives $\xi_{e,\rm nth}^{U}$ of a few percent, which is at the order-of-magnitude level comparable to the percent-level nonthermal energy fractions considered in previous studies~\citep{Inoue_2019ApJ...880...40I,LeBihan_2026arXiv261009676L}.

Fig.~\ref{fig:diffuse_representative_power_law} shows the all-sky astrophysical multimessenger intensities compared with observational measurements. The models reproduce the broad X-ray background and generate a substantial MeV gamma-ray component through primary nonthermal electrons (and positrons) and electromagnetic cascades. Our MeV intensity remains below the observed background by a factor of $\sim 2$ although the MeV flux could be enhanced by the effect of reacceleration~\cite{Murase_2020PhRvL.125a1101M}.
For neutrinos, the original prediction of Ref.~\cite{Murase_2020PhRvL.125a1101M} (MKM20PRL) in the $10$-$100$~TeV range remains consistent with the latest IceCube data within the systematic uncertainties~\citep{Murase_2026arXiv260220145M}.
By explicitly accounting for the Eddington-ratio distribution, our three representative models broadly reproduce the IceCube Combined Fit segmented spectrum below $\sim10$\,PeV and lie largely within the envelope of the log-parabola fit. Above $\sim10$~PeV, however, the predicted spectra decline steeply and fall below the highest-energy segment, suggesting that an additional component may be required there.

We investigate the AGN populations that dominate the all-sky neutrino emission at different energies using the representative Models~A$^\prime$, C$^\prime$, and D$^\prime$ described in Section~\ref{sect:diffuse_spectra}.
To identify the dominant source populations at a given observed neutrino energy $E_\nu$, we define the differential contribution to the all-sky neutrino intensity as
\begin{equation}
\mathcal{W}_\nu(E_\nu;z,L_X,\lambda_{\rm Edd}) \equiv \frac{d^3(E_\nu^2\Phi_\nu)}{dz\,d\log_{10}L_X\,d\log_{10}\lambda_{\rm Edd}}.
\label{eq:neutrino_population_weight}
\end{equation}
For each source property $Y\in\{\lambda_{\rm Edd},L_X,z\}$, we integrate $\mathcal{W}_\nu$ over the other two properties, which gives the contribution to the all-flavor neutrino intensity per logarithmic interval in $Y$.
We define the effective value as the location of its global maximum:
\begin{equation}
Y^{\rm eff}(E_\nu) = \operatorname*{arg\,max}_{Y} \left[\frac{d(E_\nu^2\Phi_\nu)}{d\log_{10}Y}\right].
\label{eq:energy_dependent_effective_property}
\end{equation}
It is noted that the logarithmic contribution for redshift includes a Jacobian factor:
\begin{equation}
\frac{d(E_\nu^2\Phi_\nu)}{d\log_{10}z} = (\ln 10)\,z \int\!\!\int \mathcal{W}_\nu\, d\log_{10}L_X\,d\log_{10}\lambda_{\rm Edd}.
\label{eq:redshift_jacobian}
\end{equation}
These effective quantities give the source properties that contribute most, per logarithmic interval, to the observed all-sky neutrino intensity. They depend on both the AGN population distribution and the source neutrino spectra, including cosmological propagation.

Fig.~\ref{fig:energy_dependent_population_contributions} shows $\lambda_{\rm Edd}^{\rm eff}$, $L_X^{\rm eff}$, and $z^{\rm eff}$ as functions of $E_\nu$. 
In all three models, $\varepsilon_{\nu}^{\rm pk}$ shows a step near $\lambda_{\rm Edd}\sim0.1$, which arises from the abrupt transition of the optical/UV spectral template at this Eddington ratio. Models~C$^\prime$ and D$^\prime$ show an additional step at $\lambda_{\rm Edd}=0.4$, caused by the step-function coronal-size prescription (Eq.~\ref{eq:coronal_radius_stepped}).
We find that all three quantities generally decrease with increasing $E_\nu$. At lower energies, AGNs with higher Eddington ratios, higher X-ray luminosities, and higher redshifts contribute relatively more. At higher energies, the main contribution shifts to nearby, less luminous AGNs with lower Eddington ratios. Over most of the energy range, Model~A$^\prime$ gives larger effective Eddington ratios, luminosities, and redshifts than Models~C$^\prime$ and D.

\section{Discussion}
\label{sect:parameter_dependence}

\subsection{Impacts of Upper and Lower Limits of the Eddington Ratio}
\label{sect:eddington_limits}

\begin{figure*}[t]
\centering
\includegraphics[width=\textwidth]
{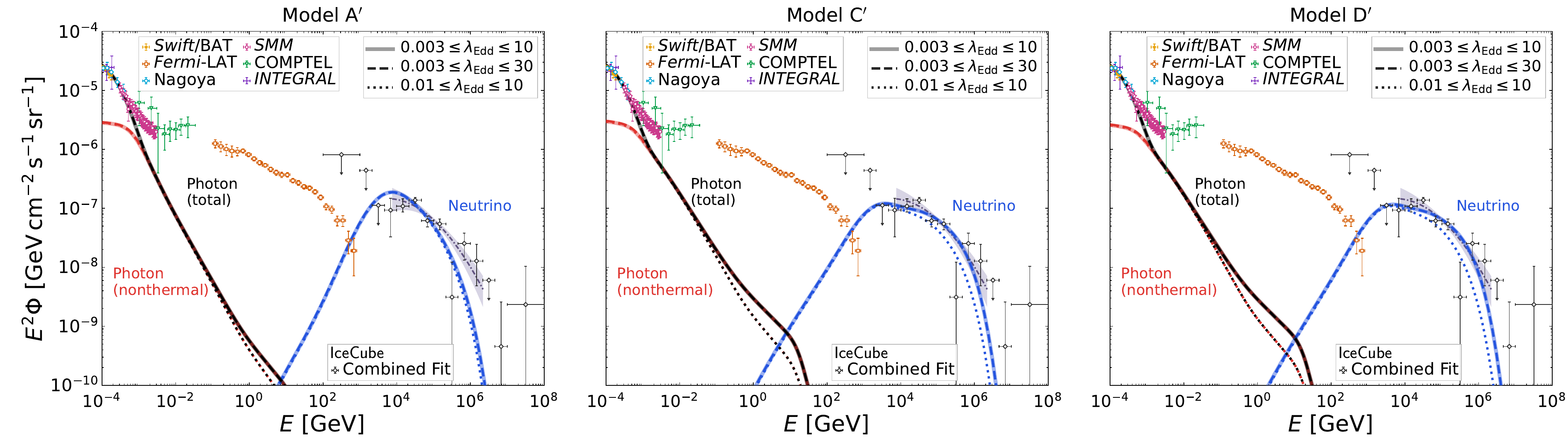}
\caption{
Similar to Fig.~\ref{fig:diffuse_representative_power_law}, but for different Eddington-ratio integration limits in Models~A$^\prime$, C$^\prime$, and D$^\prime$.
Different line styles correspond to different integration intervals in $\lambda_{\rm Edd}$, as indicated in the legend.}
\label{fig:lambda_boundary_dependence}
\end{figure*}

The Eddington-ratio range over which the standard geometrically thin disk model remains applicable is uncertain. Theoretical considerations suggest a transition to RIAFs near $\lambda_{\rm Edd} \sim 3\times10^{-3}$ \citep{Mahadevan_1997ApJ...477..585M}, whereas observational studies indicate changes in accretion-flow properties around $\lambda_{\rm Edd} \sim 10^{-2}$ \citep{Ruan_2019ApJ...883...76R}. The upper boundary is also uncertain, particularly in the super-Eddington regime, where the disk-corona properties may differ substantially \citep{Laurenti_2022A&A...657A..57L}. We therefore examine the sensitivity of the predicted all-sky neutrino and gamma-ray intensities to the adopted Eddington-ratio integration limits, using the representative model realizations with the parameters listed in Table~\ref{tab:diffuse_model_parameters}.
Taking $3\times10^{-3}\leq\lambda_{\rm Edd}\leq10$ as the fiducial interval (solid lines), we consider three alternatives: $3 \times 10^{-3} \leq \lambda_{\rm Edd} \leq 30$ (dashed lines), and $10^{-2}\leq\lambda_{\rm Edd}\leq10$ (dotted lines).  
These boundaries are applied to the neutrino and gamma-ray calculations, while the Comptonized X-ray intensity is calculated using the complete valid Eddington-ratio support. 

Similar to Fig.~\ref{fig:diffuse_representative_power_law}, Fig.~\ref{fig:lambda_boundary_dependence} shows the resulting all-sky multimessenger intensities.
Varying the lower Eddington-ratio limit has minor impacts on the high-energy neutrino spectrum. In Models~C$^\prime$ and~D$^\prime$, raising the lower limit to $10^{-2}$ reduces the emission above $\sim100$~TeV. In contrast, extending the upper limit from $\lambda_{\rm Edd}=10$ to $30$ has a negligible effect on both the photon and neutrino spectra. 
We find the high-energy part of the all-sky neutrino spectrum is therefore more sensitive to the lower boundary, consistent with the low effective Eddington ratios of the AGNs that dominate the emission at these energies (Fig.~\ref{fig:energy_dependent_population_contributions}). 
At even lower Eddington ratios, RIAFs in low-luminosity AGNs may provide an additional contribution to the PeV neutrino flux~\citep{Kimura_2015ApJ...806..159K,Kimura_2021NatCo..12.5615K,Murase_2026arXiv260220145M}.
Overall, varying the Eddington-ratio boundaries within physically plausible ranges does not substantially alter the ability of any of the models to reproduce the observed all-sky multimessenger spectrum.

\subsection{Dependence on Coronal Magnetization and Turbulence}
\label{sect:magnetic_dependence}

\begin{figure*}[t]
\centering
\includegraphics[width=\textwidth]{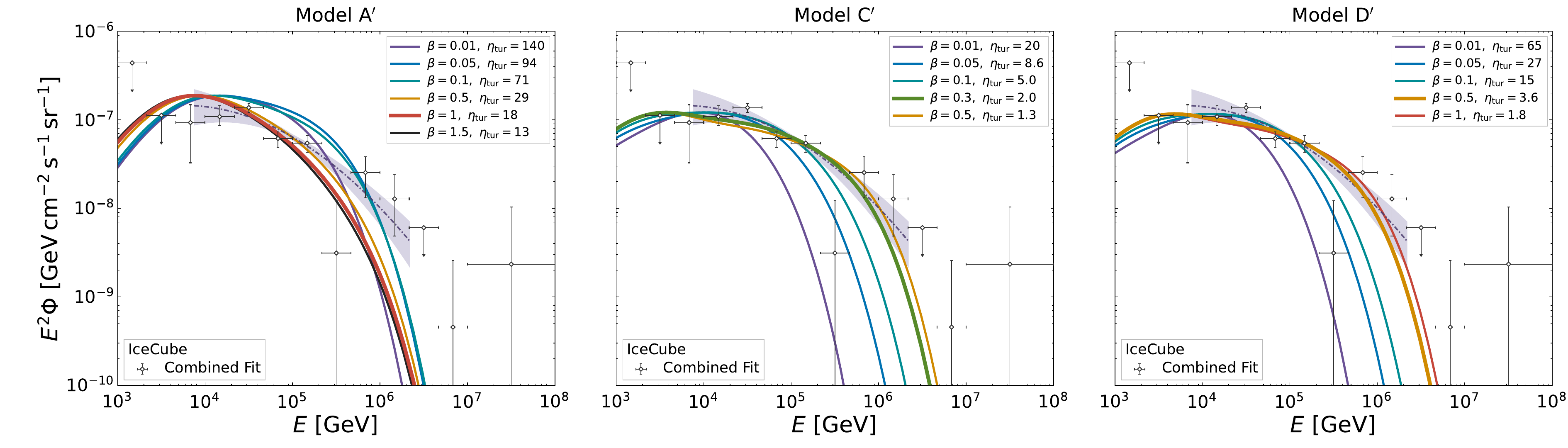}
\caption{All-sky all-flavor neutrino intensity for different $(\beta,\eta_{\rm tur})$ combinations (see legend) that give peak energies and intensities similar to those of the representative Models~A$^\prime$, C$^\prime$, and D$^\prime$ (thick curves), with all other parameters fixed.}
\label{fig:beta_eta_neutrino}
\end{figure*}

Some of the coronal parameters have degeneracy in predicting neutrino spectra. Here, we investigate the dependence on the plasma beta $\beta=P_{\rm th}/P_B$ and acceleration efficiency parameter $\eta_{\rm tur}$. For fixed coronal geometry and plasma properties, $B\propto\beta^{-1/2}$ and the proton magnetization is $\sigma_p \approx (3\mathcal{R}\beta)^{-1}$. Using the Alfv\'en speed $V_A=c[\sigma_p/(1+\sigma_p)]^{1/2}$, the turubulent acceleration time scales as $t_{\rm acc}\propto\eta_{\rm tur}(\beta + (3\mathcal{R})^{-1})\beta^{(2-q)/2}$ at a fixed proton energy~\citep{Murase_2020PhRvL.125a1101M}. Maintaining the same acceleration time therefore requires approximately $\eta_{\rm tur}\propto\beta^{(q-2)/2}/(\beta+(3\mathcal{R})^{-1})$. 

Starting from the representative Models~A$^\prime$, C$^\prime$, and D$^\prime$ in Table~\ref{tab:diffuse_model_parameters}, we vary $\beta$ and adjust $\eta_{\rm tur}$ to find spectra with peak intensities similar to those of the adopted models, keeping the other parameters fixed. 
Despite the similar peak intensities, the spectral peaks tend to shift to slightly lower energies as $\beta$ increases. These parameter combinations illustrate an approximate degeneracy between $\beta$ and $\eta_{\rm tur}$.
The selected $(\beta,\eta_{\rm tur})$ combinations are indicated in Fig.~\ref{fig:beta_eta_neutrino}, and only those with $\eta_{\rm tur}\geq1$ are shown. The corresponding fits in the $(\log_{10}\beta,\log_{10}\eta_{\rm tur})$ plane give $\eta_{{\rm tur},A^\prime} \propto \beta^{-0.48}$, $\eta_{{\rm tur},C^\prime} \propto \beta^{-0.71}$, and $\eta_{{\rm tur},D^\prime} \propto \beta^{-0.79}$.
These slopes depart from the scaling expected from the acceleration time alone, reflecting the effects of synchrotron losses, particle escape, and integration over the AGN population. For example, at fixed coronal structure and proton energy, $B\propto\beta^{-1/2}$ and hence $t_{p,\rm syn}\propto\beta$. 

Along these sequences, a larger $\beta$ combined with a smaller $\eta_{\rm tur}$ generally produces a more extended high-energy neutrino tail, particularly for Models~C$^\prime$ and D$^\prime$. Physically, a smaller $\eta_{\rm tur}$ shortens the acceleration time, while a larger $\beta$ weakens the magnetic field and hence synchrotron cooling, allowing protons to reach higher energies. 
The extended tail improves agreement with the IceCube data at $1$-$10$~PeV. The predicted intensity tends to be below the central value of the IceCube measurement at $10$-$100$~PeV, which indicates the necessity of another source population (e.g., jetted AGN embedded in galaxy clusters and groups~\citep{Murase_2020PhRvL.125a1101M,Fang_2018NatPh..14..396F}, RIAFs in low-luminosity AGNs~\citep{Murase_2026arXiv260220145M,Kimura_2015ApJ...806..159K,Kimura_2021NatCo..12.5615K}, blazars~\citep{Murase_2014PhRvD..90b3007M,Padovani_2015MNRAS.452.1877P,Palladino_2019ApJ...871...41P}, low-luminosity gamma-ray bursts~\citep{Murase_2006ApJ...651L...5M,Yu_2026ApJ..1002L..45Y} and magnetars~\citep{Murase_2009PhRvD..79j3001M}). These comparisons illustrate the sensitivity of the predicted spectrum to $\beta$ and $\eta_{\rm tur}$ without establishing a statistical preference for any particular parameter combination.

\subsection{Impact of the Eddington-Ratio Distribution and Coronal-Size Scaling}
\label{sect:radius_dependence}

\begin{figure*}[t]
\centering
\subfloat[]{\includegraphics[width=0.49\linewidth]{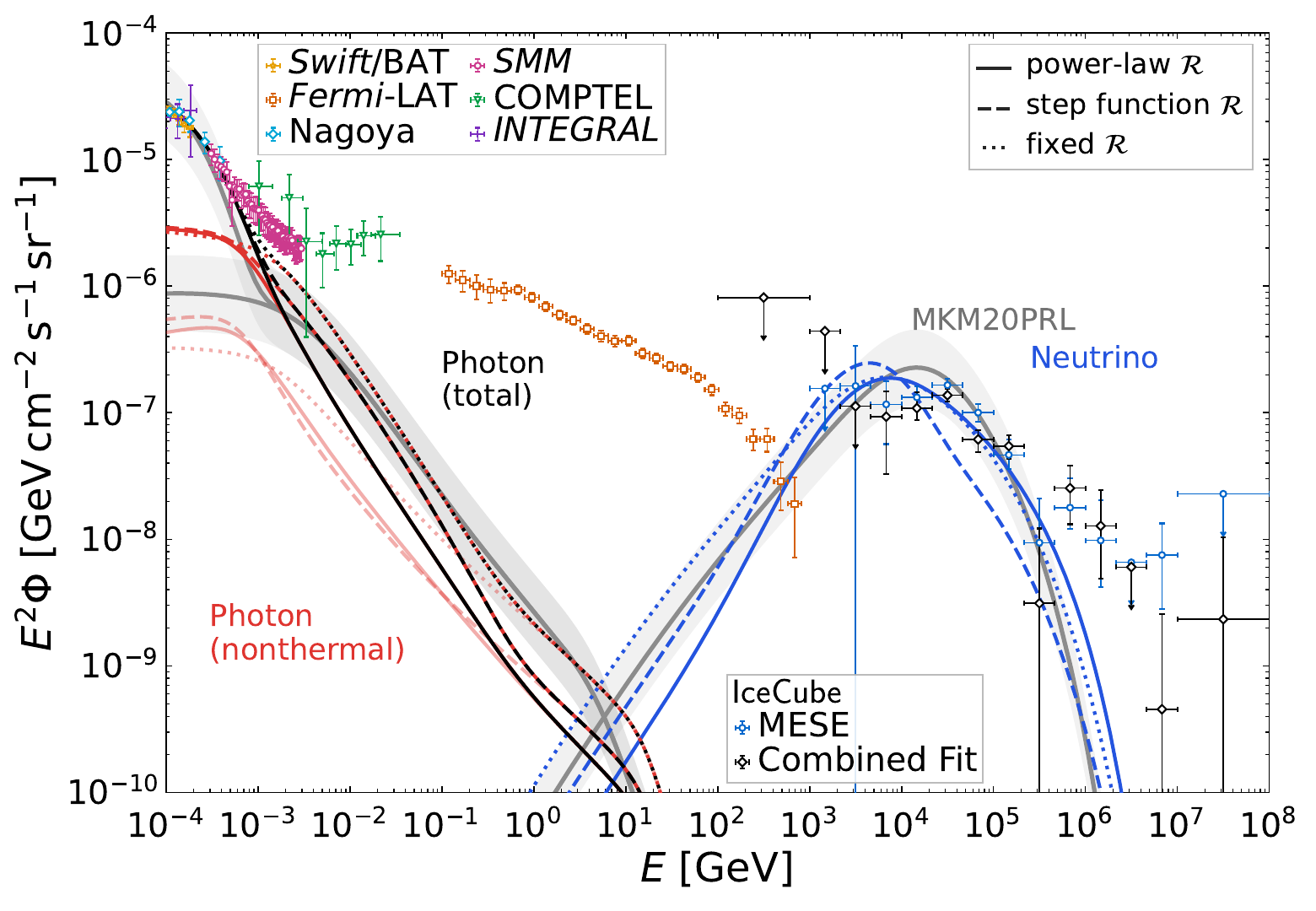}\label{fig:coronal_size_scaling_A}}
\hfill
\subfloat[]{\includegraphics[width=0.49\linewidth]{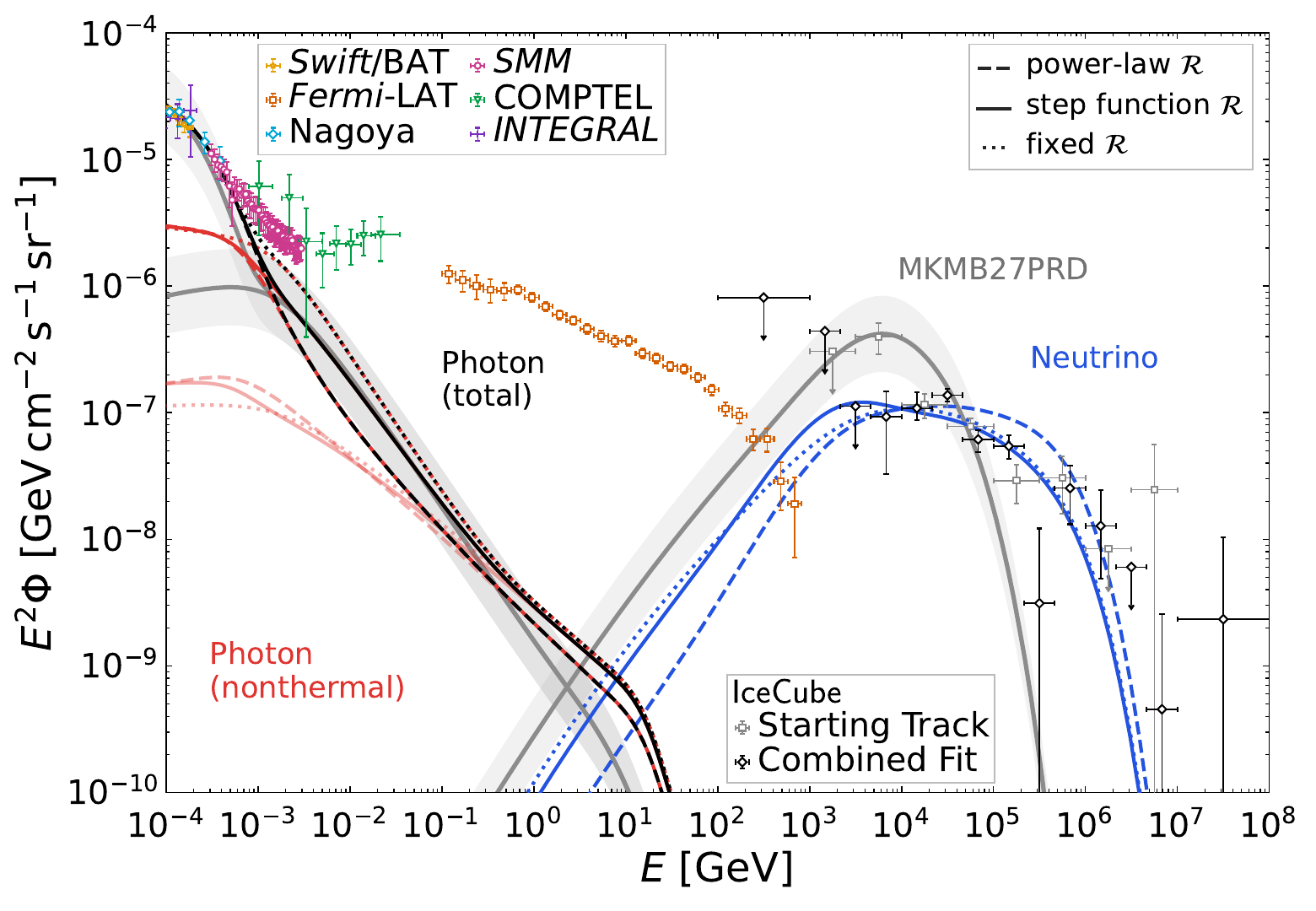}\label{fig:coronal_size_scaling_C}}
\caption{Similar to Fig.~\ref{fig:diffuse_representative_power_law}, but showing the effects of the Eddington-ratio distribution and the coronal-size prescription on the all-sky intensities for (a) Model~A$^\prime$ and (b) Model~C$^\prime$. In each panel, different line styles correspond to the power-law, step-function, and fixed-$\mathcal{R}$ prescriptions, as indicated in the legend, and gray curves show the original spectra of MKM20PRL and MKMB27PRD, respectively, from Fig.~2 of Ref.~\cite{Murase_2026arXiv260220145M}. For comparison, panel (a) additionally shows the IceCube MESE all-flavor segmented spectrum~\citep{DVN/ZBO52I_2026}, and panel (b) the enhanced starting track event selection~\citep{IceCube_2024PhRvD.110b2001A}.}
\label{fig:coronal_size_scaling}
\end{figure*}

To investigate how the coronal-size prescription affects the all-sky multimessenger spectra, we compare three prescriptions, namely the power-law scaling (Eq.~\ref{eq:coronal_radius_eddington}), the step function (Eq.~\ref{eq:coronal_radius_stepped}), and a fixed size of $\mathcal{R}=30$, for the representative Models~A$^\prime$ and C$^\prime$ adopted in Section~\ref{sect:diffuse_spectra} (Fig.~\ref{fig:coronal_size_scaling}). All other parameters, as well as the population and integration settings, are the same as in Fig.~\ref{fig:diffuse_representative_power_law}, except for the proton injection fraction $f_{\rm inj}^{1\,\mathrm{TeV}}$, which is adjusted for each prescription. For the power-law, step-function, and fixed-size prescriptions, we adopt $f_{\rm inj}^{1\,\mathrm{TeV}}=4.0\times10^{-5}$, $9.2\times10^{-5}$, and $2.4\times10^{-4}$ for Model~A$^\prime$, and $2.6\times10^{-5}$, $6.5\times10^{-5}$, and $7.2\times10^{-5}$ for Model~C$^\prime$, respectively. These values are chosen such that the all-flavor neutrino flux at 10~TeV matches that of the representative case, i.e., the power-law prescription for Model~A$^\prime$ and the step-function prescription for Model~C$^\prime$.

The three prescriptions yield similar all-flavor neutrino fluxes at $\sim10$~TeV, but their spectral shapes differ above $\sim100$~TeV. In particular, the power-law prescription produces a more extended high-energy tail than the step-function prescription. Understanding how coronal properties depend on the Eddington ratio is therefore important for more definitive multimessenger tests of the AGN-corona scenario.

The gray curves show the reference spectra of MKM20PRL and Model~C (labeled as MKMB27PRD) provided by Ref.~\cite{Murase_2026arXiv260220145M}. Compared with these, our population-integrated calculation with the same fixed size (blue dotted curves) produces a more extended high-energy neutrino tail. At $300$~TeV, a substantial fraction of this emission comes from relatively low-luminosity ($L_X\lesssim10^{42}$-$10^{43}\,\mathrm{erg\,s^{-1}}$) and low-Eddington-ratio ($\lambda_{\rm Edd}\lesssim0.01$-$0.1$) AGNs, which highlights the importance of retaining the Eddington-ratio distribution when assessing the high-energy contribution of these sources.

\section{Summary and Conclusion}
\label{sect:sum}

In this work, we investigated the impact of the Eddington ratio on the contributions of magnetically powered AGN coronae to the CXB, EGB, and ENB. By combining the specific accretion-rate distributions of Refs.~\cite{Zou_2024ApJ...964..183Z,Zou_2025ApJ...992..176Z} with the galaxy stellar-mass function of Ref.~\cite{Wright_2018MNRAS.480.3491W} and the XLF of Ref.~\cite{Ueda_2014ApJ...786..104U}, we first constructed a joint AGN population density $\tilde{\rho}_{\rm AGN}(\log_{10}L_X,\log_{10}\lambda_{\rm Edd};z)$.
We note that this construction is independent of theoretical models for high-energy emission, and our joint distribution will provide a useful framework for future population studies of AGN accretion and high-energy emission across different theoretical models.

We combined this population model with the magnetically powered corona framework of Refs.~\cite{Murase_2020PhRvL.125a1101M,Murase_2026arXiv260220145M} to calculate the CXB, EGB, and ENB by explicitly integrating over the Eddington-ratio distribution.
In our representative models, quasithermal coronal electrons (and positrons) reproduce the broadband CXB, while nonthermal protons and primary nonthermal electrons (and positrons) contribute substantially to the ENB and the MeV gamma-ray background, respectively. 
At the individual-source level, both the neutrino and gamma-ray luminosities scale with X-ray luminosity, as theoretically predicted~\cite{Murase_2020PhRvL.125a1101M,Murase_2026arXiv260220145M}. Our work showed the existence of substantial scatter associated with variations in the Eddington ratio, and  our representative models also reproduced the neutrino luminosity of NGC~1068 inferred from the IceCube data within $2\sigma$.

We found that accounting for the full Eddington-ratio distribution can enhance the all-sky neutrino flux above $\sim100$~TeV compared with calculations that adopt a single representative Eddington ratio. In our representative Models~A$^\prime$, C$^\prime$, and D$^\prime$, the all-sky neutrino emission around $\sim10$~TeV receives relatively larger contributions from more X-ray-luminous ($L_X^{\rm eff} \sim 10^{43}-10^{44}\,\mathrm{erg\,s^{-1}}$), higher-Eddington-ratio ($\lambda_{\rm Edd}^{\rm eff} \sim 0.1-1$), and more distant ($z^{\rm eff} \sim 1$) AGNs, whereas the contributions at higher energies shift toward nearby sources with lower X-ray luminosities and Eddington ratios. In particular, relatively low-luminosity AGNs with $z^{\rm eff} \lesssim 0.5$, $L_X^{\rm eff} \lesssim 10^{42}-10^{43}\,\mathrm{erg\,s^{-1}}$ and $\lambda_{\rm Edd}^{\rm eff} \lesssim 0.01$ play an important role in extending the neutrino spectrum into the PeV range. These results suggested that neutrinos at different energies can provide complementary constraints on AGN populations, with PeV neutrinos preferentially tracing nearby AGNs ($z^{\rm eff}\sim0.5$) and $10-100$~TeV neutrinos tracing more distant AGNs ($z^{\rm eff}\sim1$).

We also examined the influences of theoretical priors such as the Eddington-ratio boundaries and coronal parameters.
Raising the lower Eddington-ratio limit from $3\times10^{-3}$ to $10^{-2}$ can reduce the neutrino emission above $\sim100$~TeV, particularly in Models~C$^\prime$ and D$^\prime$, whereas extending the upper limit from 10 to 30 has a negligible effect on both the photon and neutrino spectra. However, variations in these limits within the physically plausible ranges considered do not change the main conclusions.
Different prescriptions for the coronal radius yield similar neutrino intensities at $\sim10$~TeV, while the predicted spectral shapes differed above $\sim100$~TeV. We further identified an approximate degeneracy between the plasma beta $\beta$ and the acceleration efficiency parameter $\eta_{\rm tur}$. Along the parameter sequences considered, a larger $\beta$ combined with a smaller $\eta_{\rm tur}$ generally produces a more extended high-energy neutrino tail, although some parameter combinations require highly efficient turbulence-driven acceleration.

Our calculations account for the dependence of the AGN population distribution, coronal X-ray spectra, and coronal radius on the Eddington ratio. Within each representative model, we assumed that the proton injection normalization $f_{\rm inj}^{1\,\mathrm{TeV}}$ and the plasma beta $\beta$ were independent of $\lambda_{\rm Edd}$. In principle, both parameters can vary with $\lambda_{\rm Edd}$. Such variations, together with a possible variation of the magnetizations across the AGN population can further contribute to the scatter in the neutrino luminosity and spectrum.
Dedicated radiation magnetohydrodynamic simulations showed that coronal properties depend on the mass accretion rate and the amount of large-scale poloidal magnetic flux threading the inner accretion disk (e.g., Refs.~\cite{Jiang_2019ApJ...885..144J,Liska_2022ApJ...935L...1L,Liska_2024ApJ...966...47L}). Our results therefore highlight the importance of extending such simulations to a wide range of Eddington ratios to constrain the dependence of coronal magnetization and turbulence on $\lambda_{\rm Edd}$ and reduce uncertainties in the predicted neutrino spectrum.
Despite these uncertainties, our results demonstrated that incorporating the Eddington-ratio distribution is important for us to understand the all-sky astrophysical neutrino background and the diversity of neutrio-active galaxies. We concluded that more definitive multimessenger tests of this scenario would require measurements of the Eddington ratios of individual AGNs and a better understanding of the dependence of coronal properties on the Eddington ratio.


\medskip
\begin{acknowledgments}
We thank W. Niel Brandt, Zhibo Yu, and Fan Zou for valuable discussions and suggestions regarding the construction of the joint AGN population distribution. We are particularly grateful to Fan Zou for suggesting an approach to combining the specific accretion-rate distributions of Refs.~\cite{Zou_2024ApJ...964..183Z,Zou_2025ApJ...992..176Z}.
Y.-J.W. and K.M. acknowledge the NSF Grant No. AST-2308021 and support from the Institute for Gravitation and the Cosmos of The Pennsylvania State University. 
K.M. also acknowledges Mamoru Yanagisawa for his generous donation and continuous support throughout this project.

\textit{AI-use disclosure.}
The authors used OpenAI Codex and Claude, under human supervision, for assistance with author-developed code provided in Refs.~\citep{Murase_2020PhRvL.125a1101M,Murase_2026arXiv260220145M}, figure presentation, and language polishing. All scientific analyses, interpretations, and conclusions were made by the authors, who take full responsibility for the content of this work.

\end{acknowledgments}

\appendix

\section{Effect of the $L_X$-$L_{\rm bol}$ Relation}
\label{sect:lx_lbol_effect}

\begin{figure}[t]
\centering
\includegraphics[width=\linewidth]{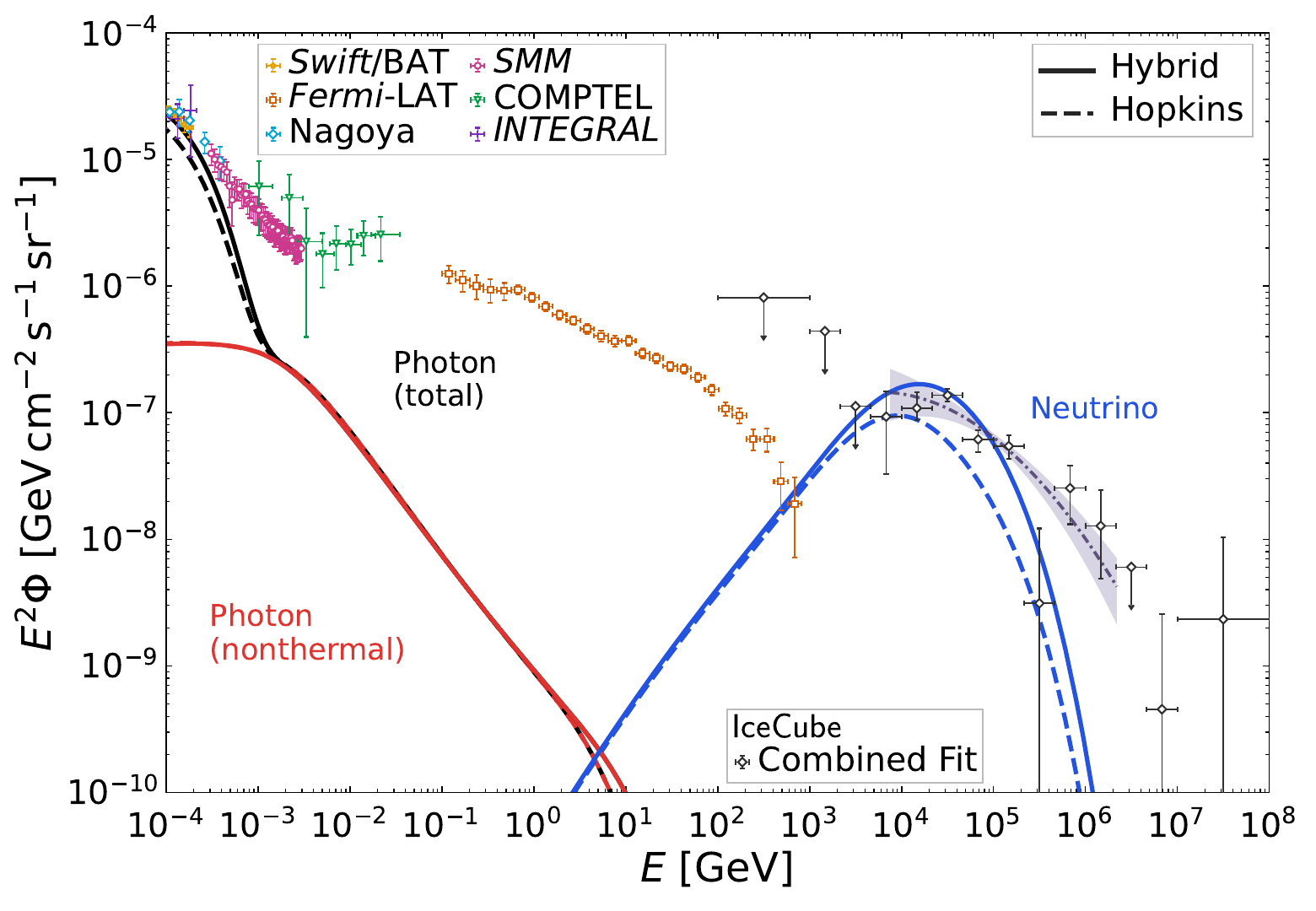}
\caption{Similar to Fig.~\ref{fig:diffuse_representative_power_law}, but for the MKM20PRL of Ref.~\cite{Murase_2026arXiv260220145M}, calculated with the effective-Eddington-ratio approximation. Solid and dashed curves adopt our hybrid and the \citet*{Hopkins_2007ApJ...654..731H} $L_X$-$L_{\rm bol}$ relations, respectively.}
\label{fig:diffuse_bolometric_comparison}
\end{figure}

The bolometric luminosity, and hence the Eddington ratio assigned to a source of given $L_X$ and $M_{\rm BH}$, depends on the adopted $L_X$-$L_{\rm bol}$ relation. To assess this effect, we follow the approximate approach of Ref.~\cite{Murase_2026arXiv260220145M}, in which each source of given $L_X$ is assigned a single effective Eddington ratio $\lambda_{\rm Edd}^{\rm eff}$ instead of an Eddington-ratio distribution, and adopt the original Model~A parameters of that work. We integrate the XLF of Ref.~\cite{Ueda_2014ApJ...786..104U} over $10^{42}\leq L_X/(\mathrm{erg\,s^{-1}})\leq10^{46}$ and $0\leq z\leq5$ with $f_{\rm CT}=1.5$, and restrict the neutrino and nonthermal photon contributions to $0.003 \leq \lambda_{\rm Edd}^{\rm eff} \leq 10$. We compare the results obtained with the relation of Ref.~\cite{Hopkins_2007ApJ...654..731H}, as used in Ref.~\cite{Murase_2026arXiv260220145M}, with those obtained with our hybrid relation.
As shown in Fig.~\ref{fig:diffuse_bolometric_comparison}, the resulting all-sky neutrino intensities differ by a factor of $\sim2$, which is consistent with the systematic uncertainties considered in Ref.~\cite{Murase_2026arXiv260220145M}. This difference is also comparable to the systematic uncertainties associated with the AGN population model, indicating that the choice of the $L_X$-$L_{\rm bol}$ relation does not qualitatively change our conclusions.

\section{Calibration of the Black Hole-Stellar Mass Relation}
\label{appendix:mass_relation}

We infer the intrinsic black hole-stellar mass relation, parameterized by Eq.~\ref{eq:mass_relation}, using constraints from the local ERDF. We first construct the joint distribution $\tilde{\rho}_{\rm AGN} (\log_{10}L_x,\log_{10}\lambda_{\rm Edd}; z)$ following the method described in Section~\ref{sect:population} and calculate the ERDF $\dfrac{d\rho_{\rm AGN}}{d\log_{10}\lambda_{\rm Edd}} (z)$ using Eq.~\ref{eq:eddington_ratio_distribution_function}. We then average this ERDF over the local redshift range $0.01<z<0.3$, weighted by the comoving volume element, to obtain the volume-averaged ERDF $\dfrac{d\rho_{\rm AGN}}{d\log_{10}\lambda_{\rm Edd}}$. We compare this prediction with $\dfrac{d\rho_{\rm AGN}^{\rm BASS22}}{d\log_{10}\lambda_{\rm Edd}}$, obtained from the all-AGN ERDF reported in Table~E2 of \citet{Ananna_2022ApJS..261....9A}.
Note that the BASS ERDF was derived using the luminosity-dependent bolometric correction in Eq.~(3) of \citet{Duras_2020A&A...636A..73D} and corresponds to an XLF that differs from $\dfrac{d\rho_{\rm AGN}^{\rm U14}}{d\log_{10}L_X} (z)$ adopted in our main calculations. To ensure consistency with the BASS analysis, we therefore use the same bolometric correction and the corresponding XLF $\dfrac{d\rho_{\rm AGN}^{\rm BASS22}}{d\log_{10}L_X} (z)$ for this calibration.

We scan the parameter ranges $10^3\,M_\odot \leq A_M \leq 10^{11}\,M_\odot$ and $-1 \leq \beta_M \leq 3$. For each pair $(A_M,\beta_M)$, we calculate $\dfrac{d\rho_{\rm AGN}}{d\log_{10}\lambda_{\rm Edd}}$ and compare it with $\dfrac{d\rho_{\rm AGN}^{\rm BASS22}}{d\log_{10}\lambda_{\rm Edd}}$. Minimizing the mean squared difference in logarithmic number density between the predicted ERDF and BASS ERDF yields $A_{M,0}=1.84\times10^7\,M_\odot$ and $\beta_{M,0}=0.221$.

We further refine the mass relation by exploring $A_{M,0}10^{-0.75} \leq A_M \leq A_{M,0}10^{0.75}$ and $\beta_{M,0}-0.75 \leq \beta_M \leq \beta_{M,0}+0.75$. For each parameter pair, we calculate the redshift-integrated, population-density-weighted mean Eddington ratio, $\lambda_{\rm Edd}^{\rm eff}(L_X)$, using the hybrid bolometric correction $k_X(L_{\rm bol})$ adopted in our main calculations (Eqs.~\ref{eq:kX_Duras}-\ref{eq:kX_Hopkins}). We require $\lambda_{\rm Edd}^{\rm eff}(L_X)<30$ throughout $10^{42}\,{\rm erg\,s^{-1}} \leq L_X \leq 10^{46}\,{\rm erg\,s^{-1}}$, while requiring $\dfrac{d\rho_{\rm AGN}}{d\log_{10}\lambda_{\rm Edd}}$ to agree with $\dfrac{d\rho_{\rm AGN}^{\rm BASS22}}{d\log_{10}\lambda_{\rm Edd}}$ within $0.7$ dex at every point in the ERDF fitting range. Among the parameter pairs satisfying both criteria, we adopt $A_M=1.29\times10^7\,M_\odot$ and $\beta_M=0.83$.


\bibliography{ref.bib}

\end{document}